\documentclass[preprint,12pt]{elsarticle}
\usepackage[utf8]{inputenc}
\usepackage[T1]{fontenc}
\usepackage{lmodern}
\usepackage{amsmath,amssymb,bm}
\usepackage{booktabs}
\usepackage{adjustbox}
\usepackage{graphicx}
\usepackage{algorithm}
\usepackage{algpseudocode}
\usepackage[hidelinks]{hyperref}
\input{glyphtounicode}
\hypersetup{pdftitle={Learning tilt intensity and direction in end-to-end portfolio optimization with dual-space governance},pdfauthor={Huijia Wang, Angelos Stefanidis, Zhengyong Jiang, Jionglong Su}}
\biboptions{numbers,sort&compress}
\journal{Knowledge-Based Systems}

\usepackage{array}
\usepackage{makecell}

\usepackage{placeins}

\begin{document}

\begin{frontmatter}

\title{Learning tilt intensity and direction in end-to-end portfolio optimization with dual-space governance}

\author[a]{Huijia Wang}

\author[a]{Angelos Stefanidis}

\author[a]{Zhengyong Jiang\corref{cor1}}

\ead{zhengyong.jiang02@xjtlu.edu.cn}

\author[a]{Jionglong Su}

\cortext[cor1]{Corresponding author.}

\affiliation[a]{organization={Academy of Artificial Intelligence and Advanced Technology, Xi'an Jiaotong-Liverpool University}, city={Taicang}, postcode={215412}, state={Jiangsu}, country={China}}

\begin{abstract}
\small
End-to-end portfolio optimization trains on a decision loss, so training should decide a portfolio's tilt intensity and direction. The former is how far it tilts from reference weights; the latter, which stocks it overweights. However, if the network outputs only a return signal, which the allocation layer standardizes across stocks with fixed scaling, training cannot set either directly. We show that, before weight capping, tilt intensity is then nearly constant and the direction fixed by the signal. Freeing both requires adjusting weights beyond the signal, raising two problems. First, such adjustments can offset signal changes, letting the signal scale drift from that of realized returns. Second, the portfolio can take larger style exposures, partly by chasing styles rewarded in training. We propose GovE2E (governed end-to-end), a dual-space governance framework that frees both choices while addressing both problems. A direction gate and allocation residual adjust each stock's tilt, an error budget constrains the signal's prediction error, and penalties constrain style exposure and active risk relative to equal weight. On the CSI 300 and S\&P 500, GovE2E's out-of-sample Sharpe ratios significantly exceed those of equal weight and four existing methods across seeds. At a common intensity, learned directions outperform those predicted by a two-stage model in all four market--periods, significantly in three. The error budget brings the signal scale from several times that of realized returns to a comparable level; the penalties weaken style chasing and significantly raise the Sharpe ratio when added style exposure loses money.
\end{abstract}

\begin{highlights}
\item Standardized signals with fixed scaling keep pre-cap tilt intensity nearly constant
\item Direction gate and allocation residual let training set tilt intensity and direction
\item An error budget relative to predicting zero constrains the scale of the return signal
\item Penalties anchored at equal weight curb active style exposure and style chasing
\item GovE2E outperforms equal weight and baselines out of sample on CSI 300 and S\&P 500
\end{highlights}


\end{frontmatter}

\FloatBarrier
\section{Introduction}

Classical portfolio management proceeds in two steps: asset returns are forecast first, and the forecasts are then plugged into an optimization problem to obtain weights. Forecasting minimizes prediction error, whereas the portfolio is judged by decision quality, and a smaller prediction error does not guarantee a better decision \cite{ref1}. End-to-end portfolio optimization chains the predictor and the allocation layer into a single differentiable decision pipeline and trains it directly on a portfolio-level decision loss, so that the training objective matches the investment objective. Progress in decision-focused learning \cite{ref2} has carried this approach quickly into portfolio problems, with methods that train return forecasts on a decision loss \cite{ref3,ref4,ref5,ref6} and end-to-end portfolios that map features directly to weights or embed an optimization layer \cite{ref7,ref8,ref9}.

An active portfolio's deviation involves two choices: which stocks to overweight or underweight, which we call the tilt direction, and how far to deviate overall, which we call the tilt intensity. Both are measured relative to the inverse-volatility portfolio, around which our allocation layer centers the weights (Sections 3.2 and 4.1). In active management both are investment decisions, and end-to-end training, which optimizes a portfolio-level decision loss, should learn both. If the allocation layer standardizes the return signal cross-sectionally and converts it into weights with a fixed scaling, however, decision training cannot set either directly. Specifically, consider a model whose only learnable output is the return signal, with the scaling fixed. We prove that its tilt intensity before the single-stock and industry caps is approximately constant, independent of the network parameters and the decision date, and that its tilt direction is determined entirely by the return signal (Proposition 1). In our setting, the tilt intensity before capping is about 1/6, so a stock whose signal is one standard deviation above the cross-sectional mean always receives about 18\% more weight before capping, relative to its inverse-volatility weight, than a stock at the mean. The model cannot tilt more when its information is strong or less when it is weak, and the decision loss can change the direction only indirectly, through the return signal. We study how, in a fixed universe, decision training can be allowed to set both the tilt intensity and the stock-level tilt direction while the side effects of this freedom are kept under control.

Freeing these two choices raises two problems. The first concerns the return signal. Cross-sectional standardization makes the allocation insensitive to a common rescaling of the signal, so the decision loss carries little information about its original scale \cite{ref1,ref10}. Any learnable term that adjusts the tilt outside the return signal can also offset changes in the signal, so the return signal can drift away from the scale of realized returns and lose its meaning as a return forecast (Section 4.2). The second concerns the portfolio weights. A more flexible allocation can take larger active style exposures, which may lose money in the holding period. Part of this exposure comes from the decision loss itself: its return term pushes the portfolio toward styles that paid off in training (Section 4.3). We call this part style chasing, by analogy with style investors who move funds toward styles with good past performance \cite{ref11}. The evidence on whether style premia persist is mixed, however, and factor timing is hard to profit from \cite{ref12,ref13}. Prior work has mainly studied training objectives and surrogate losses \cite{ref3,ref4,ref5,ref14} and has also examined scale invariance in decision-focused learning \cite{ref10,ref15}. We examine the specific form these two problems take in portfolio allocation once the two choices are freed, and how to constrain them.

We propose GovE2E (governed end-to-end), a dual-space governance framework for end-to-end portfolio optimization. It first lets decision training set the tilt intensity and direction and then addresses each of the two problems where it arises. A direction gate rescales, stock by stock, how strongly the standardized signal enters the allocation, and an allocation residual adds a learnable adjustment that does not pass through the return signal. Together, they make tilt intensity learnable and let the tilt direction depart from the return signal. They have no prediction labels of their own, and we call them the structural space. In the signal space, which contains the return signal, an error budget measured against the error of predicting zero constrains the scale of the signal without prescribing its direction. In the weight space, which contains the portfolio weights, penalties anchored at same-pool rebalanced equal weight (hereafter equal weight) act on style exposure, active risk relative to equal weight and exposure aligned with training-period premia. The design follows the way active portfolios are controlled in investment management, where deviations are measured against a benchmark, active risk is kept in check \cite{ref16} and the rules are fixed before testing \cite{ref17}. We therefore call the design governance.

We evaluate GovE2E on the CSI 300 and S\&P 500, with the CSI 500 as a supplementary stock pool. Method configurations are fixed in an in-sample period, and an out-of-sample period is run once after the configuration has been frozen. We compare GovE2E with equal weight, a two-stage method and three decision-focused methods. When the return signal is the model's only learnable output, training on the decision loss instead of the prediction loss changes the mean Sharpe ratio by only +0.006 to +0.026. With the direction gate and the allocation residual, tilt intensity rises from about 1/6 to above 1. At a common intensity before capping, the learned tilt directions attain higher mean Sharpe ratios than the predicted directions of a two-stage model in all six market--periods (three stock pools in two periods), significantly in five. Freeing only the overall intensity, for example through a learnable global gain, does not match GovE2E in sample. Without the error budget, the cross-sectional dispersion of the return signal is several times that of realized returns; with it, the dispersion falls below that of realized returns. Opening the structural space strengthens style chasing, and weight-space governance reduces it. In the four market--periods where the added style exposure loses money, including both CSI 500 periods, adding the governance raises the Sharpe ratio significantly. Out of sample, GovE2E attains Sharpe ratios of 0.210 and 1.600 in the two markets, significantly higher than those of equal weight and the four external baselines in tests paired over 20 training seeds.

The main contributions are as follows.

\begin{enumerate}
\item We show that, under cross-sectional standardization with a fixed scaling, a model whose only learnable output is the return signal has an approximately constant tilt intensity before capping. We introduce a direction gate and an allocation residual that make tilt intensity learnable and allow stock-level adjustments to tilt direction.
\item We address the two problems that arise once the structural space is opened, each in the space where it arises. In the signal space, we characterize how cross-sectional standardization makes the decision loss insensitive to the signal scale and how the allocation residual can offset changes in the signal. We propose an error budget relative to the error of predicting zero, which bounds the signal scale in the quadratic regime of the Huber loss and is feasible in every window. In the weight space, we identify the gradient origin of style chasing and propose penalties anchored at equal weight.
\item We test the design in rolling experiments on two markets and two periods. The experiments separate the effect of the learned tilt directions from that of the tilt intensity, measure the effect of each constraint and compare GovE2E with equal weight and four external baselines.
\end{enumerate}

Section 2 reviews related work. Section 3 sets up the problem and the differentiable decision pipeline. Section 4 presents the dual-space governance framework. Section 5 describes the experimental setup, and Section 6 reports the results. Section 7 discusses the findings, and Section 8 concludes.

\FloatBarrier
\section{Related work}

\textbf{Decision-focused learning and integrated prediction and optimization.} Decision-focused learning trains predictive models on downstream decision quality rather than on prediction error \cite{ref1,ref2,ref18,ref19}. SPO+ approximates decision regret with a convex surrogate loss \cite{ref1}, locally optimized decision losses learn task-specific surrogate losses \cite{ref14}, and the unified benchmark PyEPO makes such methods easier to compare \cite{ref20}. Recent methods include decision-focused fine-tuning (DFF), which fine-tunes a pretrained model on the decision loss \cite{ref3}; prediction loss guided decision-focused learning (PGL-DFL), which guides decision-focused training with the prediction loss \cite{ref4}; and the locally convex global loss network (LCGLN), which learns a locally convex surrogate loss \cite{ref5}. For portfolio problems, Butler and Kwon \cite{ref6} integrated return prediction into mean--variance optimization, and Sarkar et al. \cite{ref21} trained regression trees for stock selection on a decision error. Lee et al. \cite{ref22} analyzed how decision-focused learning changes return-prediction models in mean--variance portfolios, and Hu et al. \cite{ref23} showed that, in contextual linear optimization, estimate-then-optimize can attain faster regret convergence than methods that optimize decision performance directly. These studies concentrate on the design of the training objective. The insensitivity of the decision loss to positive rescaling of the prediction has been recognized in this line of work \cite{ref1}. Recent studies have either normalized predictions to accommodate this property \cite{ref10} or regularized the cost vector to stabilize training \cite{ref15}. We characterize the form this invariance takes at the portfolio allocation layer and, instead of accommodating it, constrain the signal scale with an error budget.

\textbf{Differentiable optimization layers and end-to-end portfolios.} Differentiable optimization layers embed convex problems in neural networks through implicit differentiation of the KKT conditions \cite{ref24,ref25,ref26}, and regularized prediction maps provide a unified framework for explicit maps such as softmax \cite{ref27}. Heaton et al. \cite{ref28} built portfolios from deep autoencoders of asset returns. End-to-end portfolio methods map features directly to weights and train on the Sharpe ratio \cite{ref7} or on portfolio returns \cite{ref29}. Others embed a risk-budgeting layer \cite{ref8}, a distributionally robust layer \cite{ref9} or cardinality-constrained portfolio optimization \cite{ref30} in the network. Deep reinforcement learning also treats portfolio management as a sequential decision problem \cite{ref31,ref32,ref33,ref34,ref35}. These studies focus mainly on network architecture and representation. We examine whether the allocation architecture lets decision training set the tilt intensity and direction, and how to constrain the return-signal scale and style exposure once the structural space is opened.

\textbf{Two-stage portfolio construction and the equal-weight benchmark.} Another line of work first forecasts returns with deep networks and then plugs the forecasts into an optimization model. Fu and Wang \cite{ref36} preselected assets with relational data and formed low-correlation portfolios, and Wang and Lin \cite{ref37} forecast with graph neural networks and allocated with a mean--conditional drawdown at risk (CDaR) model. The equal-weight portfolio is a benchmark that is hard to beat consistently. Optimized allocations based on sample estimates rarely outperform $1/N$ out of sample \cite{ref38}. Subsequent work constrained portfolio norms in a framework that nests shrinkage estimators and the $1/N$ portfolio \cite{ref39}, combined optimized portfolios with the $1/N$ portfolio \cite{ref40} or exploited the predictability of volatility to time the allocation \cite{ref41}. Part of the advantage of equal weighting comes from rebalancing \cite{ref42}. We anchor the governance at equal weight and incorporate style exposure and active risk into the end-to-end training objective.

\textbf{Style premia and backtesting practice.} Even the best machine-learning models attain out-of-sample $R^2$ below 1\% for monthly individual stock returns \cite{ref43}. The evidence on the persistence of style premia is mixed: a factor's return over the past year predicts its next-period return, a pattern known as factor momentum \cite{ref12}, whereas factor timing is hard to profit from in practice \cite{ref13}. We therefore do not presume the direction of premia. In-sample evidence decides whether the penalty on exposure aligned with training-period premia is switched on. Selection bias in backtests \cite{ref44,ref45}, the decay of anomalies after publication \cite{ref46} and the failure of most anomalies to replicate \cite{ref47} lead us to fix the configuration in an in-sample period and test it once in an out-of-sample period.

\FloatBarrier
\section{Problem setup and differentiable decision pipeline}

\FloatBarrier
\subsection{Setup}

The investment universe is determined by a fixed rule before each period and contains $N=100$ stocks (Section 5.1). On decision date $t$, stock $i$ has features $x_{i,t}\in\mathbb R^{11}$, and the number of valid stocks is $n_t$; a stock is valid on a date if it trades that day and none of its 11 features is missing. Features use only price and financial information available at the close of day $t$. Training and validation use only stock--day observations whose forward returns have been realized. In backtesting, valid stocks are determined from information on the decision date (Section 5.1). Portfolio weights are nonnegative and sum to one, with a single-stock cap $c_s=0.08$ and an industry cap $c_g=0.30$. The feasible set is nonempty if and only if $\sum_k\min\{c_g,n_{k,t}c_s\}\ge1$, where $n_{k,t}$ is the number of valid stocks in industry $k$. This condition holds on every decision date in the sample.

\FloatBarrier
\subsection{Differentiable decision pipeline}

The decision pipeline is a composition of maps (Fig. 1):

\begin{equation}
x_t\ \xrightarrow{E_\theta}\ (\widehat r_t,p_t,a_t)\ \xrightarrow{\Phi}\ z_t\ \xrightarrow{\mathcal E_\tau}\ \widetilde w_t\ \xrightarrow{R_\sigma}\ w^{\mathrm{risk}}_t\ \xrightarrow{\mathfrak R_t}\ w_t .
\tag{1}
\end{equation}

\begin{figure}[!htbp]
\centering
\adjustbox{max width=\linewidth}{\includegraphics{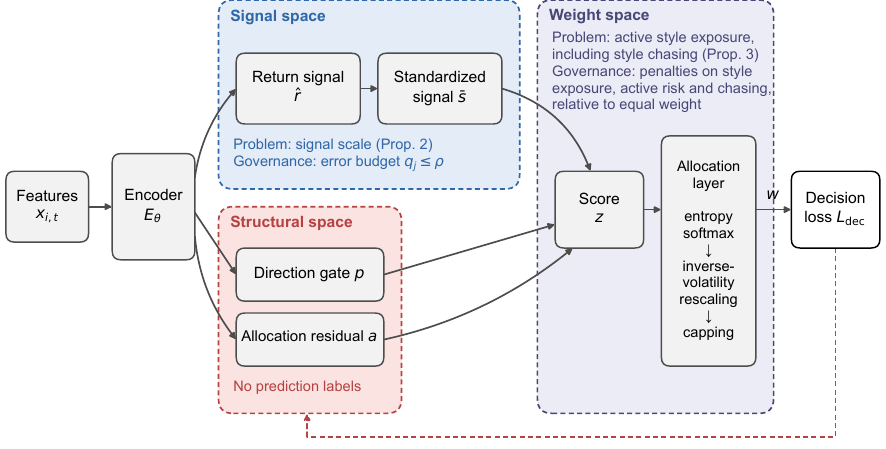}}
\caption{The dual-space governance framework. A shared encoder outputs the return signal $\widehat r$, the direction gate $p$ and the allocation residual $a$, which the score and allocation layers map to the weights $w$ (Section 3.2). The blue, red and purple boxes mark the signal space, the structural space and the weight space; the red dashed line is the gradient of the decision loss, which reaches the direction gate and the allocation residual only through the weights. The two problems and their governance are described in Sections 4.2 and 4.3.}\label{fig:1}
\end{figure}

\textbf{Representation layer.} A three-layer perceptron encoder $E_\theta$ (64, 64 and 32 units) feeds three heads. The return signal $\widehat r_{i,t}$ and the allocation residual $a_{i,t}$ are linear in the encoder output, and the direction gate $p_{i,t}\in(0,1)$ is a logistic function of a linear output. Each layer of the encoder applies layer normalization and the SiLU activation, and dropout with rate 0.15 follows the first two layers. The return signal has a prediction label. The direction gate and the allocation residual have none, and their gradients arrive only through the portfolio weights; we refer to them together as the \textbf{structural space}.

\textbf{Score layer.} Let $P=I-\mathbf 1\mathbf 1^\top/n_t$, $v=\|P\widehat r_t\|^2/n_t$, and let the cross-sectionally standardized signal be $\bar s_t=P\widehat r_t/\sqrt{v+\varepsilon}$ with the smoothing constant $\varepsilon=10^{-8}$. The map $\Phi$ in Eq.~(1) gives the allocation score

\begin{equation}
z_{i,t}=a_{i,t}+u_{i,t},\qquad u_{i,t}=p_{i,t}[\bar s_{i,t}]_+-(1-p_{i,t})[-\bar s_{i,t}]_+ ,
\tag{2}
\end{equation}

so that the direction gate scales the tilt separately for positive and negative standardized signals. For $p\equiv1/2$, $u=\bar s/2$.

\textbf{Allocation layer.} The entropy-regularized allocation $\mathcal E_\tau(z)_i\propto \exp(z_i/\tau)$ with $\tau=3$ is the unique solution of $\max_{w\ge0,\ \mathbf 1^\top w=1}\{z^\top w+\tau\mathcal H(w)\}$ \cite{ref27}, where $\mathcal H(w)=-\sum_iw_i\log w_i$. The inverse-volatility rescaling is $R_\sigma(\widetilde w)_i\propto\widetilde w_i/\sigma_{i,t}$, where $\sigma_{i,t}$ is the standard deviation of daily returns over the past $H$ trading days, with $H=20$ the holding period. The map $\mathfrak R_t$ enforces the single-stock and industry caps by iteratively capping weights and redistributing the excess (Appendix B.6), and is piecewise smooth. The first two steps combine into

\begin{equation}
\begin{aligned}
&w^{\mathrm{risk}}=\operatorname{softmax}\bigl((z-\tau\log\sigma)/\tau\bigr),\\
&\text{i.e.}\quad w^{\mathrm{risk}}_i\propto V_i\exp(z_i/\tau),\qquad V_i=\frac{\sigma_i^{-1}}{\sum_j\sigma_j^{-1}},
\end{aligned}
\tag{3}
\end{equation}

so the allocation tilts around the inverse-volatility portfolio $V$ according to the scores. Risk enters the allocation layer only through this inverse-volatility rescaling, which keeps the weights before capping in the closed form (3). With a risk term such as downside risk in the allocation problem, these weights would in general have no closed form and would require an iterative solution, so downside risk is placed in the training objective instead (Section 3.3). The whole pipeline is a composition of closed-form and piecewise smooth maps, so its gradient is obtained directly by automatic differentiation, without implicit differentiation of KKT conditions.

\FloatBarrier
\subsection{Decision objective}

Training and evaluation proceed in rolling windows (Section 5.2 and Fig. 2). In each window, the network is trained on a training segment of past decision dates, and the training epoch is selected on a later validation segment. A training batch contains $M$ historical decision dates $b=1,\dots,M$, with $M=32$ except that the last batch of an epoch may be smaller. In each epoch, the decision dates of the training segment are shuffled and split into batches without replacement. Let $r_b$ be the vector of $H$-day forward returns from decision date $b$, $R_b=w_b^\top r_b$ the portfolio return and $W=(w_1,\dots,w_M)$. The decision objective is

\begin{equation}
\begin{aligned}
&L_{\mathrm{dec}}(W)=-\frac{100}{M}\sum_bR_b+\eta\,D(W),\\
&D=\Bigl[\frac1M\sum_b[-100R_b]_+^2+\varepsilon_D\Bigr]^{1/2},
\end{aligned}
\tag{4}
\end{equation}

with $\eta=2.5$ and $\varepsilon_D=10^{-8}$. The term $D$ penalizes only decision dates with losses. The prediction label of the return signal is $r_b$. Transaction costs are charged only in the backtest.

\FloatBarrier
\section{Dual-space governance framework}

Section 4.1 frees the tilt intensity and direction. Sections 4.2 and 4.3 address the two resulting problems in the \textbf{signal space}, which contains the original return signal $\widehat r$, and in the \textbf{weight space}, which contains the portfolio weights $w$. Section 4.4 specifies which penalties are switched on in each market and gives the training algorithm. The training problem in window $j$ is

\begin{equation}
\min_\theta\ J_j=L_{\mathrm{dec}}+\lambda S+\gamma T+\mu C\qquad\text{s.t.}\quad q_j(\theta)\le\rho ,
\tag{5}
\end{equation}

where $q_j\le\rho$ is the error budget (Section 4.2), $S$, $T$ and $C$ are the three weight-space penalties (Section 4.3) with coefficients $\lambda$, $\gamma$ and $\mu$. The penalties $T$ and $C$ each rest on an assumption about the market; we call them the market-conditional penalties (Section 4.4).

\FloatBarrier
\subsection{Structural space: making tilt intensity learnable}

Let the log tilt be $\ell_i=\log(w_i/V_i)$, the deviation of the weight from the inverse-volatility portfolio. Its cross-sectional ranking and relative spacing form the \textbf{tilt direction}, that is, which stocks are overweighted and which are underweighted. Its cross-sectional standard deviation (with divisor $n_t$) is the \textbf{tilt intensity}, that is, how far the portfolio deviates overall.

\textbf{Proposition 1} (Tilt intensity with a return head only; Appendix A.1). For a fixed temperature $\tau>0$, if the allocation score is $z=\kappa\bar s+c_0\mathbf 1$ with a fixed gain $\kappa>0$, then the log tilt computed from the weights before capping, $w^{\mathrm{risk}}$, satisfies $\operatorname{sd}(\ell)=(\kappa/\tau)\sqrt{v/(v+\varepsilon)}$. For $\varepsilon=0$ and $v>0$ this equals $\kappa/\tau$ and does not depend on the network parameters, the training objective or the decision date, so the training objective can change only the tilt direction. For $\varepsilon>0$, it differs from $\kappa/\tau$ only by the factor $\sqrt{v/(v+\varepsilon)}$.

With a return head only, $\kappa=1/2$. For the three return-head-only configurations compared in Section 6.2, the factor $\sqrt{v/(v+\varepsilon)}$ exceeds 0.9997 on every decision date in both periods and all three stock pools, so the intensity before capping is about $1/6$ on every decision date. A stock whose signal is one standard deviation above the cross-sectional mean is then always tilted about 18\% more before capping than a stock at the mean ($\exp(1/6)\approx1.18$), regardless of whether the information is strong or weak. Methods that use the standardized signal directly as the score have $\kappa=1$ and an intensity of about $1/3$. In both cases the log tilt before capping equals a fixed positive multiple of the standardized signal plus a common constant (Appendix A.1), so the tilt direction is determined entirely by the return signal. The direction gate lets $\kappa$ vary across stocks, and the allocation residual changes the score without passing through the return signal. Together, they make tilt intensity learnable and let the tilt direction depart from the return signal.

\FloatBarrier
\subsection{Signal space: the scale problem and the error budget}

\textbf{Problem.} Because the allocation layer first standardizes the return signal cross-sectionally, multiplying all predictions by 100, for example raising a stock's forecast from 2\% to 200\%, leaves the portfolio nearly unchanged when the cross-sectional signal variance is large relative to the smoothing constant.

\textbf{Proposition 2} (Scale invariance; Appendix A.2). Let $\mathcal A(\widehat r,p,a)$ denote the allocation map before capping.

\begin{enumerate}
\item For $\varepsilon=0$, $v>0$ and any $c>0$ and $c_0\in\mathbb R$, $\mathcal A(c\widehat r+c_0\mathbf 1,p,a)=\mathcal A(\widehat r,p,a)$. For any $\widehat r'$ with $v>0$, setting $a'=a+u(\bar s(\widehat r),p)-u(\bar s(\widehat r'),p)$ gives $\mathcal A(\widehat r',p,a')=\mathcal A(\widehat r,p,a)$.
\item Wherever the decision pipeline is differentiable, the gradient of the decision loss with respect to the return signal satisfies $\mathbf 1^\top\nabla_{\widehat r}L_{\mathrm{dec}}=0$, and $(P\widehat r)^\top\nabla_{\widehat r}L_{\mathrm{dec}}\to0$ as $\varepsilon\to0$ with $v>0$.
\end{enumerate}

Proposition 2 shows that in the scale-invariant limit, the decision loss is insensitive to rescaling the return signal. The allocation residual can also offset changes in the signal at the score layer. Under ordinary gradient descent without weight decay, the norm of exactly scale-invariant parameters is nondecreasing \cite{ref48}. Our training uses Adam with a small weight decay (Section 5.5), to which this result does not apply directly. In our experiments, the model trained without the error budget produces return signals with a larger scale (Section 6.3).

\textbf{Remedy: error budget.} Using the Huber loss $\ell_\delta$, we define the zero-prediction benchmark and the relative error ratio

\begin{equation}
B_j=\frac1{n_j}\sum_{(i,t)}\ell_\delta(-r_{i,t}),\qquad
q_j(\theta)=\frac{1}{B_j}\cdot\frac1{n_j}\sum_{(i,t)}\ell_\delta\bigl(\widehat r_{i,t}(\theta)-r_{i,t}\bigr),
\tag{6}
\end{equation}

where the sums run over all stock--day observations in the training segment of window $j$ and $n_j$ is their number. The constraint $q_j\le\rho$ requires the model error to be at most $\rho$ times that of predicting zero ($\delta=1$, $\rho=1.25$). Because the benchmark is the error of predicting zero, the budget has the same meaning across windows and markets. This follows Gu et al. \cite{ref43}, who benchmarked individual stock return forecasts against zero because historical mean returns are too noisy. In the quadratic regime of $\ell_\delta$, where all errors and returns are smaller than $\delta$ in absolute value, $q_j=1-R^2_j$. Here $R^2_j$ is the $R^2$ on the training segment measured against predicting zero, so the budget requires $R^2_j\ge1-\rho=-0.25$. An alternative is to add the error ratio to the objective with a fixed weight, that is, to train on $L_{\mathrm{dec}}+\omega\,q_j$ with a prespecified $\omega\ge0$. Section 6.3 compares this fixed-weight error term with the error budget.

\textbf{Properties.} In the quadratic regime, $q_j\le\rho$ implies $\|\widehat r\|_2/\|r\|_2\le1+\sqrt\rho$, so the signal scale is bounded. For the Huber loss in general, $q_j$ of a rescaled signal tends to 1 as the scale tends to zero, by continuity at the zero prediction ($B_j>0$). Because $\rho>1$, a signal in any direction can meet the budget after suitable rescaling (Appendix A.4). The budget is therefore feasible in every window and rules out no signal direction.

\FloatBarrier
\subsection{Weight space: style chasing and governance anchored at equal weight}

\textbf{Problem.} Opening the structural space allows larger active style exposure, and the return term in the decision loss gives part of it a definite direction: toward styles that paid off in training. Holding-period style returns depend on the exposures taken and the realized factor returns. Let $Z_b$ be the style factor exposure matrix on decision date $b$, whose columns are the 11 input features standardized cross-sectionally on that date (Appendix B). The cross-sectional regression $r_b=\alpha_b\mathbf 1+Z_bf_b+\epsilon_b$ gives the factor returns $f_b$. Equal weight is $e_b=\mathbf 1/n_b$, the active style exposure is $\zeta_b=Z_b^\top(w_b-e_b)$, the training-period premium $\bar f$ is the average of $f_b$ over the decision dates of the training segment, and its direction is $\xi=\bar f/\|\bar f\|$.

\textbf{Proposition 3} (Style chasing; Appendix A.3). The portfolio return decomposes as $R_b=e_b^\top r_b+\zeta_b^\top f_b+(w_b-e_b)^\top\epsilon_b$. For a common exposure $\zeta$ across decision dates, the gradient of the style component $-(100/M)\sum_b\zeta^\top f_b$ of the return term with respect to $\zeta$ has expectation $-100\bar f$ over the random partition of the training segment into batches.

Hence the return term pushes active style exposure along the training-period premium. Whether such exposure pays off depends on whether the premium persists in the holding period, and the evidence on this is mixed \cite{ref12,ref13} (Appendix A.3). The allocation residual can also add active style exposure in other directions, which can lose money as well. The style and active-risk penalties therefore act on deviations in every direction, whereas the anti-chasing penalty acts only on exposure aligned with the training-period premium.

\textbf{Remedy: penalties anchored at equal weight.} Let $\chi_k=\operatorname{sign}(\bar f_k)$ and define

\begin{equation}
\begin{aligned}
&S=\frac1M\sum_b\|\zeta_b\|_2^2,\qquad
C=\frac1M\sum_b\sum_k\bigl[\chi_k\zeta_{b,k}\bigr]_+^2 ,\\
&T=\Bigl[\frac1M\sum_b\bigl(100\,(w_b-e_b)^\top r_b\bigr)^2+\varepsilon_T\Bigr]^{1/2},
\end{aligned}
\tag{7}
\end{equation}

where $S$ measures style exposure, $C$ is the anti-chasing penalty, which counts, factor by factor, only exposure with the same sign as the training-period premium, and $T$ is the active risk relative to equal weight \cite{ref16}, measured as the root mean square of active returns in the batch ($\varepsilon_T=10^{-8}$). All three are minimized at equal weight and are convex in the weights. The penalties use equal weight, the evaluation benchmark, as their reference. The allocation layer is centered on the inverse-volatility portfolio $V$, which already underweights more volatile stocks. Using $V$ as the reference would incorporate that volatility exposure into the benchmark. With these penalties, as long as the trained portfolio attains an objective $J_j$ no higher than that of equal weight, any style exposure relative to equal weight must be paid for by an improvement in the decision loss (Appendix A.5). The same holds for active risk and for exposure aligned with the training-period premium whenever the corresponding coefficient, $\gamma$ or $\mu$, is positive (Section 4.4).

\textbf{Division of labor.} The weight-space penalties depend only on the weights. By Proposition 2, they are nearly blind to the signal scale as long as the cross-sectional signal variance both before and after rescaling is large relative to the smoothing constant. The error budget depends only on the signal and cannot constrain deviations that pass through the allocation residual. The two forms of governance therefore cannot replace each other (Appendix A.5).

\FloatBarrier
\subsection{Market-conditional penalties and training algorithm}

\textbf{Market-conditional penalties.} The style penalty is switched on in all markets ($\lambda=1$). The active-risk penalty, whose coefficient $\gamma$ is selected in each window, presumes that active returns persist across windows; the anti-chasing penalty ($\mu=3$) presumes that training-period premia do not persist. Each is switched on only when the signs of in-sample indicators support its assumption (Appendix C.5). These rules switch on the active-risk penalty in the A-share markets and the anti-chasing penalty for the S\&P 500.

Which penalties are switched on is decided from the in-sample period and, like $\lambda$ and $\rho$, fixed before the out-of-sample period. The evaluation thus forms a two-level nested validation \cite{ref49}: the inner level trains and selects models within each window, and the outer level fixes the configuration in the in-sample period and tests it in the out-of-sample period \cite{ref17}.

\textbf{Training.} Algorithm 1 summarizes the training procedure in a single window. When the active-risk penalty is switched on, $\gamma$ is selected in each window from $\Gamma=\{0,0.5,1\}$ by the validation objective $L^{\mathrm{val}}_{\mathrm{dec}}+\lambda S^{\mathrm{val}}$, which does not involve $\gamma$. The 120 decision dates of the validation segment contain only six nonoverlapping 20-day holding periods, so the candidate set is limited to three values. Selecting hyperparameters by a decision objective on the validation segment, rather than by prediction error, follows the same idea as the coupled validation of Mortaz and Vinel \cite{refMV}. The error budget is imposed approximately with a minibatch augmented Lagrangian $J_j+\nu(q_j-\rho)+(\varpi/2)[q_j-\rho]_+^2$, and the multiplier $\nu$ is updated by projection on the constraint violation after each epoch ($\varpi=0.1$; $\nu$ starts at 0.1, with step size 0.05 and projection onto $[0,5]$). Appendix B.5 reports how often the selected models meet the budget on the training segment.

\begin{algorithm}[!htbp]
\caption{Training in a single window}\label{alg:1}
\begin{algorithmic}[1]
\Require training and validation segments of window $j$; parameters $\theta_{j-1}$ from the previous window; candidate set $\Gamma$ ($\Gamma=\{0\}$ if the active-risk penalty is off); the market-conditional penalties that are switched on.
\Ensure test-period weights.
\State Compute the zero-prediction benchmark $B_j$; if the anti-chasing penalty is on, compute $\chi$ from cross-sectional regressions on the training segment.
\State For each $\gamma\in\Gamma$: initialize at $\theta_{j-1}$ and solve problem (5) approximately with the augmented Lagrangian. After each epoch, compute two quantities on the validation segment: the error ratio relative to $B_j$, averaged over all stock--day observations as in Eq.~(6), and the value of $J_j$, computed in batches of $M$ decision dates and averaged with weights equal to the number of decision dates in each batch. Select the epoch with the lowest $J_j$ among those whose error ratio does not exceed $\rho$; if none does, select the epoch whose error ratio exceeds $\rho$ by the least, breaking ties by the lower $J_j$.
\State Select $\widehat\gamma_j$ that minimizes $L^{\mathrm{val}}_{\mathrm{dec}}+\lambda S^{\mathrm{val}}$.
\State Generate the test-period weights with the model for $\widehat\gamma_j$.
\end{algorithmic}
\end{algorithm}

\FloatBarrier
\section{Experimental setup}

The experiments evaluate the framework in five respects: overall performance (Section 6.1), the effect of the structural space (Section 6.2), the effect of the error budget (Section 6.3), the effect of the weight-space governance (Section 6.4), and sensitivity to the holding period and trading conditions (Section 6.5).

\FloatBarrier
\subsection{Data and stock pool}

We report results mainly for the CSI 300 and the S\&P 500, the representative large-cap indices of the Chinese A-share and US markets. The two markets also differ in which market-conditional penalty is switched on (Section 4.4): the active-risk penalty for the A-share market and the anti-chasing penalty for the S\&P 500. The CSI 500, which consists of 500 A-share stocks ranked after the CSI 300 constituents by size and liquidity, belongs to the same market as the CSI 300 and uses the same penalties. It is evaluated under the same protocol. Its results are reported in Appendix C, and its out-of-sample performance is discussed in Section 7.

For the A-share markets we use historical index constituents, daily prices and fundamentals, with industries defined by the Shenwan level-1 classification. For the S\&P 500 we build the universe from 1596 historical constituent snapshots over 2005--2026 to correct for survivorship bias and take fundamentals from company filings with the U.S. Securities and Exchange Commission (SEC). Forward returns missing during a holding period, for example because a stock is delisted or acquired, are set to zero. Each market uses 11 price, risk--liquidity and fundamental features. For the S\&P 500, 12--1-month momentum replaces year-on-year net income growth (Table B.1). Fundamentals are aligned to announcement or filing dates.

At the start of each period, 100 stocks are selected once by an index-like rule and kept fixed within the period. Starting from the most recent historical constituents before the period, we remove stocks with trading coverage below 95\% over the preceding 412 trading days and stocks whose average daily trading value is below the median of eligible candidates. From the remaining stocks, we keep the 100 with the largest average free-float market capitalization.

\FloatBarrier
\subsection{Rolling training and evaluation}

Training and evaluation proceed in rolling windows (Fig. 2). Each trading day is one sample, consisting of the features of the valid stocks on that day, and its label is the return over the following $H=20$ trading days. On decision date $t$, the preceding 412 trading days are divided in chronological order into four segments: a 252-day training segment, used to update the network parameters; a 20-day purge; a 120-day validation segment, used to select the training epoch and the coefficient $\gamma$ of the active-risk penalty (Section 4.4); and a 20-day label-realization segment. Because each label spans the following 20 days, the label intervals of adjacent samples overlap by 19 days, and the label of the last training sample extends 20 days beyond the training segment. The 20 days of the purge are therefore used for neither training nor validation, so that no training label overlaps the validation segment \cite{ref50}. Likewise, the label-realization segment ensures that all validation labels are realized before $t$. The selected model forms portfolio weights on $t$, which are held for 20 trading days, the test holding period.

\begin{figure}[!htbp]
\centering
\adjustbox{max width=\linewidth}{\includegraphics{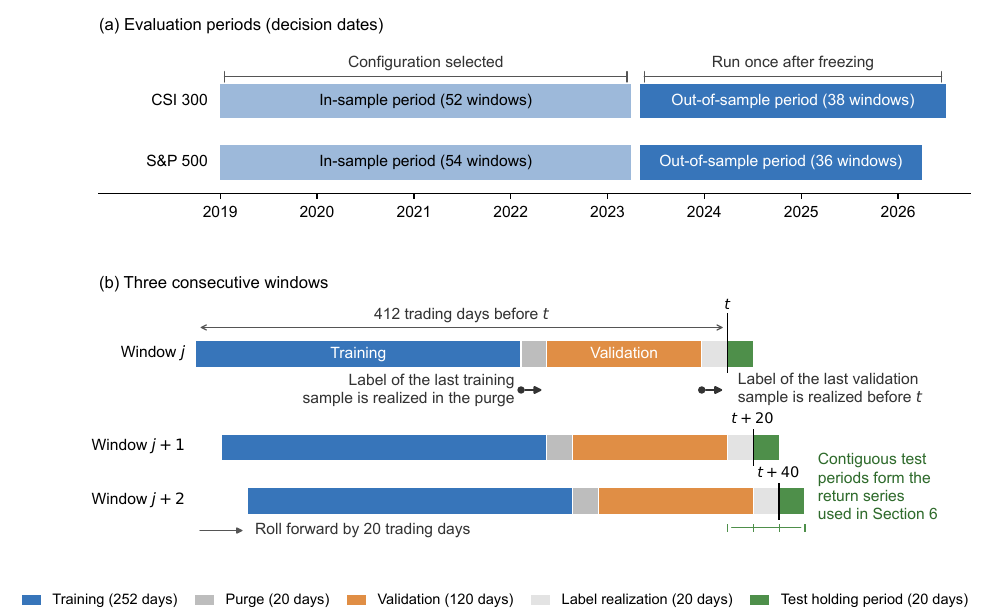}}
\caption{Rolling training and evaluation. (a) Ranges of decision dates in the two periods. (b) Three consecutive windows: each decision date $t$ uses the preceding 412 trading days. The arrows below window $j$ mark the 20-day label intervals of the last training sample and the last validation sample. The window moves forward by 20 trading days, and the test holding periods of consecutive windows are contiguous.}\label{fig:rolling}
\end{figure}

The window then moves forward by 20 trading days and the procedure is repeated on the next decision date. The test holding periods of consecutive windows are contiguous and form the return series on which all economic metrics in Section 6 are computed. The network parameters are initialized randomly in the first window of each period, and each later window starts from the parameters selected in the previous window.

The windows fall into two periods according to their decision dates (Fig. 2(a)). In the in-sample period, decision dates run from January 2019 to March 2023 (52 windows for the A-share markets and 54 for the S\&P 500), and all method configurations are chosen in this period. In the out-of-sample period, decision dates run from May 2023 to June 2026 for the A-share markets (38 windows) and from May 2023 to March 2026 for the S\&P 500 (36 windows). This period is run once after all configurations, code and evaluation criteria have been frozen. The universe is reselected by the same rule at its start, and 20 trading days separate its first decision date from the end of the holding period of the last in-sample window. The test holding periods in the in-sample period are also out of sample for the network parameters. The term in-sample refers to the choice of method configurations. Results for an early test period (2015--2018) with a different stock pool are reported in Table C.1.

\FloatBarrier
\subsection{Comparison methods}

\textbf{Same-pool rebalanced equal weight} resets the weights to $1/n_t$ within the same stock pool in every holding period and is charged at the same cost rates and rules.

\textbf{External baselines} comprise a two-stage method and three decision-focused methods. PTO (predict-then-optimize) trains the return signal on the prediction loss alone and then passes it to the allocation layer \cite{ref1}. DFF pretrains on the prediction loss and then fine-tunes on the decision loss with a bounded multiplicative correction \cite{ref3}. PGL-DFL guides decision-focused training with the gradient of the prediction loss \cite{ref4}, and LCGLN approximates the decision loss with a learned surrogate loss \cite{ref5}. The four methods share the stock pool, rolling protocol, cost rates and random seeds with GovE2E and are connected to the same allocation layer. All four use the standardized return signal directly as the allocation score, so they differ from one another only in the training method. Implementation details are given in Appendix B.

\textbf{Ablation variants} remove or replace components of GovE2E (Table 1). The weight-space governance of GovE2E follows the rule of Section 4.4: the style penalty plus window-by-window selection of the active-risk penalty for the CSI 300, and the style penalty plus the anti-chasing penalty for the S\&P 500.

\begin{table}[!htbp]
\centering
\footnotesize
\setlength{\tabcolsep}{3.6pt}
\caption{Comparison methods and ablation variants.}\label{tab:1}
\renewcommand{\arraystretch}{1.1}
\begin{adjustbox}{max width=\linewidth}
\begin{tabular}{@{}>{\raggedright\arraybackslash}p{.22\linewidth}>{\raggedright\arraybackslash}p{.18\linewidth}>{\raggedright\arraybackslash}p{.16\linewidth}>{\raggedright\arraybackslash}p{.19\linewidth}>{\raggedright\arraybackslash}p{.12\linewidth}@{}}
\toprule
Method & Structure & Signal space & Weight space & Used in \\
\midrule
GovE2E & Return head, direction gate, allocation residual & Error budget & Style penalty and market-conditional penalties & Tables 2--4 \\
Without error budget & As GovE2E & None & As GovE2E & Table 4 \\
Fixed-weight error term & As GovE2E & Fixed-weight error term $\omega q_j$ & Style penalty & Fig. C.1 \\
Without weight-space governance & As GovE2E & Error budget & None & Table 3 \\
Without structural space & Return head only & Error budget & As GovE2E & Table 3 \\
End-to-end, return head only & Return head only & Error budget & None & Table 3 \\
Two-stage, return head only & Return head only & Prediction loss only & None & Table 3 \\
PTO, DFF, PGL-DFL, LCGLN & Return head; standardized signal as score & Method-specific training & None & Table 2 \\
Same-pool rebalanced equal weight & -- & -- & -- & Tables 2, 3 \\
\bottomrule
\end{tabular}
\end{adjustbox}
\par\vspace{3pt}
\parbox{\linewidth}{\footnotesize Note: ``Return head only'' means that the direction gate is fixed at 0.5 and the allocation residual is removed. In the fixed-weight comparison of Fig. C.1, the error budget is likewise combined with the style penalty only. The two-stage return-head-only model and PTO differ in the allocation score, with $\kappa=1/2$ for the former and $\kappa=1$ for the latter (Section 4.1). A dash means not applicable.}
\end{table}

\FloatBarrier
\subsection{Evaluation metrics}

The economic metrics are the annualized return (AR), the Sharpe ratio (SR), the maximum drawdown (MDD) and the Calmar ratio, all computed from holding-period returns net of transaction costs. Let $R_t$ be the portfolio return in holding period $t$ ($t=1,\dots,Q$), $A=252/H$ the number of holding periods per year and $\mathrm{NAV}_t=\prod_{s\le t}(1+R_s)$ the net asset value on rebalancing dates, with $\mathrm{NAV}_0=1$. Then

\begin{equation}
\begin{aligned}
&\mathrm{AR}=\Bigl[\prod_{t=1}^{Q}(1+R_t)\Bigr]^{A/Q}-1,\qquad \mathrm{SR}=\sqrt{A}\,\frac{\bar R-r_f/A}{s_R},\\
&\mathrm{MDD}=\max_{t}\Bigl(1-\frac{\mathrm{NAV}_t}{\max_{0\le s\le t}\mathrm{NAV}_s}\Bigr),\qquad \mathrm{Calmar}=\frac{\mathrm{AR}}{\mathrm{MDD}},
\end{aligned}
\tag{8}
\end{equation}

where $\bar R$ and $s_R$ are the sample mean and standard deviation of holding-period returns and $r_f=1.5\%$ is the annual risk-free rate. Maximum drawdowns are reported as negative numbers in the tables, and the Calmar ratio is computed per seed and then averaged.

Two mechanism metrics correspond to the two problems in Sections 4.2 and 4.3. The \textbf{signal scale ratio} is the ratio of the cross-sectional standard deviation of the return signal to that of realized returns, averaged over windows. The \textbf{chasing coefficient} $\beta$ measures the chasing part of the second problem: it is the average projection of the active style exposure $\zeta_t$ (Section 4.3) on the historical premium direction $\xi_t^{\mathrm{hist}}$. This direction comes from mean factor returns over the most recent 392 trading days for which the forward returns are known before the decision date. Computational details are given in Appendix B.3.

\FloatBarrier
\subsection{Implementation and statistical inference}

\textbf{Implementation.} For the A-share markets, the buying commission is 0.03\% and the selling commission is 0.03\% plus a stamp duty of 0.05\%, the rate in force since August 2023, applied throughout the sample. For the S\&P 500, the commission is 0.03\% on both sides. Costs are charged on the difference between the target weights and the pre-rebalancing drifted holdings. We use Adam with a learning rate of $10^{-3}$, a weight decay of $10^{-5}$ and gradient-norm clipping at 1.0. The learning rate is halved after three consecutive epochs without improvement in the augmented-Lagrangian objective on the validation segment, and training runs for at most 30 epochs with an early-stopping patience of 5. The external baselines use the same epoch limit and early-stopping rule.

\textbf{Statistical inference.} GovE2E, the external baselines, the ablation variants in Table 1 and the fixed-weight comparison in Fig. C.1 are each run with 20 random seeds. Tables report seed means. For comparisons with equal weight, we apply the Wilcoxon signed-rank test to the per-seed differences in annualized return, Sharpe ratio and Calmar ratio relative to equal weight. We obtain 95\% intervals of the Sharpe difference from 10,000 bootstrap resamples of the seeds. Comparisons between methods and between configurations pair the seeds and use the same test. ``Significant'' refers to $p<0.05$ in this test, and ``significantly outperforms'' to $p<0.05$ with a positive mean. The effect of the error budget is assessed by a non-inferiority test: the 95\% interval of the paired Sharpe difference between GovE2E and the variant without the error budget must have a lower bound above the prespecified margin of \ensuremath{-}0.08.

\FloatBarrier
\section{Results}

\FloatBarrier
\subsection{Overall performance}

\begin{table}[!htbp]
\centering
\footnotesize
\setlength{\tabcolsep}{2.3pt}
\caption{Economic performance of GovE2E, the external baselines and same-pool rebalanced equal weight.}\label{tab:2}
\renewcommand{\arraystretch}{1.1}
\begin{adjustbox}{max width=\linewidth}
\begin{tabular}{@{}>{\raggedright\arraybackslash}p{.23\linewidth}cccccccc@{}}
\toprule
 & \multicolumn{4}{c}{In-sample (2019--2023)} & \multicolumn{4}{c}{Out-of-sample (2023--2026)} \\
\cmidrule(lr){2-5} \cmidrule(lr){6-9}
Method & AR (\%) & SR & MDD (\%) & Calmar & AR (\%) & SR & MDD (\%) & Calmar \\
\midrule
\multicolumn{9}{@{}l}{\textit{Panel A: CSI 300}} \\
GovE2E & \textbf{17.30} & \textbf{0.850} & \ensuremath{-}15.8 & \textbf{1.12} & \textbf{3.90} & \textbf{0.210} & \ensuremath{-}22.0 & \textbf{0.19} \\
PTO & 12.29 & 0.652 & \ensuremath{-}15.0 & 0.82 & 1.32 & 0.075 & \ensuremath{-}19.0 & 0.07 \\
DFF & 12.28 & 0.649 & \ensuremath{-}15.4 & 0.80 & 0.99 & 0.057 & \ensuremath{-}19.0 & 0.05 \\
PGL-DFL & 11.56 & 0.624 & \ensuremath{-}14.4 & 0.81 & 1.92 & 0.103 & \ensuremath{-}18.1 & 0.11 \\
LCGLN & 12.33 & 0.662 & \textbf{\ensuremath{-}13.7} & 0.90 & 2.52 & 0.137 & \textbf{\ensuremath{-}15.9} & 0.16 \\
Same-pool rebalanced equal weight & 14.90 & 0.698 & \ensuremath{-}16.6 & 0.90 & 1.41 & 0.092 & \ensuremath{-}22.3 & 0.06 \\
GovE2E \ensuremath{-} equal weight & +2.40 & +0.152 &  & +0.22 & +2.49 & +0.118 &  & +0.12 \\
(positive seeds, $p$) & \makecell{(16/20, \\ $<0.001$)} & \makecell{(19/20, \\ $<0.001$)} &  & \makecell{(17/20, \\ $<0.001$)} & \makecell{(17/20, \\ $<0.001$)} & \makecell{(17/20, \\ $<0.001$)} &  & \makecell{(17/20, \\ $<0.001$)} \\
\midrule
\multicolumn{9}{@{}l}{\textit{Panel B: S\&P 500}} \\
GovE2E & \textbf{16.82} & \textbf{0.728} & \ensuremath{-}28.6 & \textbf{0.59} & \textbf{19.21} & \textbf{1.600} & \textbf{\ensuremath{-}7.7} & \textbf{2.54} \\
PTO & 14.98 & 0.692 & \ensuremath{-}27.1 & 0.55 & 16.30 & 1.443 & \ensuremath{-}9.5 & 1.71 \\
DFF & 14.98 & 0.692 & \ensuremath{-}27.2 & 0.55 & 16.31 & 1.450 & \ensuremath{-}9.5 & 1.72 \\
PGL-DFL & 15.06 & 0.709 & \ensuremath{-}27.3 & 0.55 & 15.82 & 1.440 & \ensuremath{-}9.3 & 1.71 \\
LCGLN & 14.92 & 0.720 & \textbf{\ensuremath{-}25.5} & 0.58 & 15.23 & 1.403 & \ensuremath{-}9.0 & 1.69 \\
Same-pool rebalanced equal weight & 16.13 & 0.709 & \ensuremath{-}27.2 & \textbf{0.59} & 17.39 & 1.490 & \ensuremath{-}9.1 & 1.91 \\
GovE2E \ensuremath{-} equal weight & +0.68 & +0.019 &  & 0.00 & +1.82 & +0.110 &  & +0.64 \\
(positive seeds, $p$) & \makecell{(12/20, \\ 0.22)} & \makecell{(10/20, \\ 0.45)} &  & \makecell{(8/20, \\ 0.87)} & \makecell{(15/20, \\ 0.005)} & \makecell{(13/20, \\ 0.033)} &  & \makecell{(20/20, \\ $<0.001$)} \\
\bottomrule
\end{tabular}
\end{adjustbox}
\par\vspace{3pt}
\parbox{\linewidth}{\footnotesize Note: All methods are averaged over 20 seeds. AR, annualized return; SR, Sharpe ratio; MDD, maximum drawdown. Bold marks the best value in each column; for MDD, the shallowest. The last two rows of each panel give the mean paired difference over seeds between GovE2E and equal weight in AR (percentage points), SR and the Calmar ratio, with the number of seeds with a positive difference and the $p$-value of the Wilcoxon signed-rank test in parentheses.}
\end{table}

\begin{figure}[!htbp]
\centering
\adjustbox{max width=\linewidth}{\includegraphics{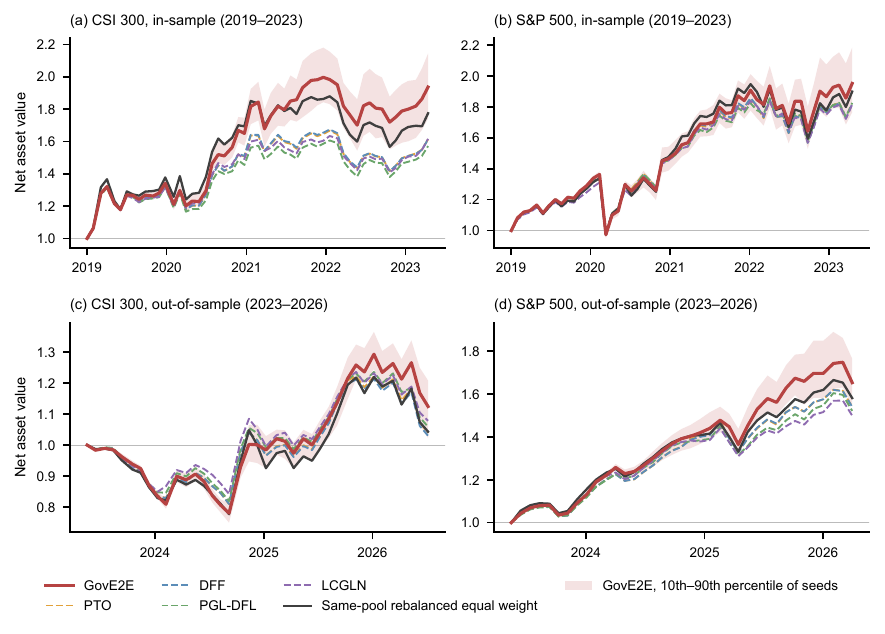}}
\caption{Net asset values of all methods. Each line compounds the seed-averaged holding-period returns, net of transaction costs. The light red band spans the 10th to 90th percentiles of the per-seed net asset values of GovE2E. All methods use 20 seeds.}\label{fig:2}
\end{figure}

GovE2E has the highest mean annualized return and Sharpe ratio among the methods in Table 2 in both markets and both periods. Its out-of-sample Sharpe ratios are 0.210 on the CSI 300 and 1.600 on the S\&P 500. Both are significantly higher than those of equal weight (0.092 and 1.490) and every external baseline in paired tests across seeds (Table 2 and Table C.2). In sample on the S\&P 500, none of the differences from equal weight in annualized return, Sharpe ratio or Calmar ratio is statistically significant.

Most external baselines have lower Sharpe ratios than equal weight. Their maximum drawdowns are shallower than GovE2E's in three of the four market--periods. All four share a tilt intensity of about 1/3 (Section 4.1), so their differences from GovE2E in Table 2 reflect both the training method and the freedom of the allocation. Section 6.2 uses ablations to compare fixed and learnable allocation structures.

In both out-of-sample periods, GovE2E's advantage in net asset value emerges mainly in the second half (Fig. 3). Including the CSI 500 and the early test period, Wilcoxon tests across the 20 seeds show that GovE2E has a significantly higher Sharpe ratio than equal weight in six of nine market--periods and a significantly lower one only on the CSI 500 out of sample (Table C.1). Section 7 discusses this result.

\FloatBarrier
\subsection{Effect of the structural space}

\begin{table}[!htbp]
\centering
\footnotesize
\setlength{\tabcolsep}{3.6pt}
\caption{Effect of the structural space and the weight-space governance.}\label{tab:3}
\renewcommand{\arraystretch}{1.1}
\begin{adjustbox}{max width=\linewidth}
\begin{tabular}{@{}>{\raggedright\arraybackslash}p{.30\linewidth}cccccccc@{}}
\toprule
 & \multicolumn{4}{c}{CSI 300} & \multicolumn{4}{c}{S\&P 500} \\
\cmidrule(lr){2-5} \cmidrule(lr){6-9}
Configuration & \makecell{Tilt \\ intensity} & SR, In & SR, Out & \makecell{MDD, Out \\ (\%)} & \makecell{Tilt \\ intensity} & SR, In & SR, Out & \makecell{MDD, Out \\ (\%)} \\
\midrule
\multicolumn{9}{@{}l}{\textit{Panel A: Tilt intensity, Sharpe ratio and out-of-sample maximum drawdown}} \\
(1) Two-stage, return head only & 0.17 & 0.639 & 0.095 & \ensuremath{-}18.0 & 0.17 & 0.705 & 1.392 & \ensuremath{-}9.1 \\
(2) End-to-end, return head only & 0.17 & 0.647 & 0.121 & \textbf{\ensuremath{-}16.3} & 0.17 & 0.711 & 1.409 & \ensuremath{-}9.1 \\
(3) End-to-end, return head only, governed (without structural space) & 0.17 & 0.648 & 0.113 & \ensuremath{-}17.6 & 0.17 & 0.715 & 1.444 & \ensuremath{-}8.8 \\
(4) Full structure without weight-space governance & 1.43 & \textbf{0.854} & 0.066 & \ensuremath{-}18.1 & 1.46 & 0.647 & \textbf{1.641} & \ensuremath{-}11.6 \\
(5) GovE2E & 1.30 & 0.850 & \textbf{0.210} & \ensuremath{-}22.0 & 1.02 & \textbf{0.728} & 1.600 & \textbf{\ensuremath{-}7.7} \\
Same-pool rebalanced equal weight & -- & 0.698 & 0.092 & \ensuremath{-}22.3 & -- & 0.709 & 1.490 & \ensuremath{-}9.1 \\
\bottomrule
\end{tabular}
\end{adjustbox}
\par\smallskip
\begin{adjustbox}{max width=\linewidth}
\begin{tabular}{@{}>{\raggedright\arraybackslash}p{.31\linewidth}cccc@{}}
\toprule
 & \multicolumn{2}{c}{CSI 300} & \multicolumn{2}{c}{S\&P 500} \\
\cmidrule(lr){2-3} \cmidrule(lr){4-5}
Comparison & In & Out & In & Out \\
\midrule
\multicolumn{5}{@{}l}{\textit{Panel B: Paired Sharpe differences}} \\
Training comparison with a return head only, (2) \ensuremath{-} (1) & \makecell{+0.008 \\ (14/20, 0.030)} & \makecell{+0.026 \\ (20/20, $<0.001$)} & \makecell{+0.006 \\ (14/20, 0.058)} & \makecell{+0.017 \\ (15/20, 0.024)} \\
Opening the structural space, (4) \ensuremath{-} (2) & \makecell{+0.207 \\ (19/20, $<0.001$)} & \makecell{\ensuremath{-}0.054 \\ (6/20, 0.16)} & \makecell{\ensuremath{-}0.064 \\ (2/20, $<0.001$)} & \makecell{+0.232 \\ (18/20, $<0.001$)} \\
Adding the weight-space governance, (5) \ensuremath{-} (4) & \makecell{\ensuremath{-}0.005 \\ (9/20, 0.67)} & \makecell{+0.144 \\ (15/20, 0.006)} & \makecell{+0.081 \\ (17/20, 0.001)} & \makecell{\ensuremath{-}0.041 \\ (7/20, 0.28)} \\
Structural space under governance, (5) \ensuremath{-} (3) & \makecell{+0.201 \\ (20/20, $<0.001$)} & \makecell{+0.098 \\ (16/20, 0.001)} & \makecell{+0.013 \\ (9/20, 0.55)} & \makecell{+0.156 \\ (16/20, 0.002)} \\
\bottomrule
\end{tabular}
\end{adjustbox}
\par\vspace{3pt}
\parbox{\linewidth}{\footnotesize Note: Means over 20 seeds. In, in-sample; Out, out-of-sample. Tilt intensity is the cross-sectional standard deviation of the log tilt computed from the weights after capping in the out-of-sample period (Section 4.1). Configurations (1) and (2) have no weight-space governance, and (3) has the same governance as GovE2E; (1) is trained on the prediction loss only, and (2)--(5) use the error budget. In Panel A, bold marks the best value among the configurations in each column; for MDD, the shallowest. Panel B gives the mean paired Sharpe difference over seeds, with the number of seeds with a positive difference and the $p$-value of the Wilcoxon signed-rank test in parentheses. Results without the error budget are given in Table 4.}
\end{table}

Opening the structural space raises the tilt intensity from about 1/6, close to the intensity before capping given by Proposition 1, to above 1 (Panel A of Table 3). Under the same governance, it raises the Sharpe ratio in all four market--periods, significantly so on the CSI 300 in both periods and on the S\&P 500 out of sample, by 0.098--0.201 (last row of Panel B of Table 3). By comparison, with a return head only, training on the decision loss rather than the prediction loss changes the mean Sharpe ratio by only +0.006 to +0.026 (first row of Panel B).

At a common tilt intensity of 0.5 before capping, portfolios rebuilt using GovE2E's learned directions have higher mean Sharpe ratios than portfolios rebuilt using the predicted directions of the two-stage model in configuration (1). This holds in all six market--periods, including both CSI 500 periods. Five differences are statistically significant. The S\&P 500 out-of-sample difference is +0.042 ($p=0.14$, Table C.3). The comparison concerns the direction learned by the complete model, after weight-space governance and capping, and does not separate the contributions of the direction gate and the allocation residual (Appendix C.2).

Tilt intensity alone does not substitute for the structural space. When the intensity of the two-stage model is tuned ex post, its Sharpe ratio remains 0.116 to 0.158 below that of the better of configurations (4) and (5) on the CSI 300 in both periods and on the S\&P 500 out of sample ($p\le0.002$). On the S\&P 500 in sample, it is 0.023 below GovE2E ($p=0.29$). Adding a global gain learned by the decision loss to the return-head-only model does not lift it above GovE2E in any of the three stock pools in sample (Table C.4).

\FloatBarrier
\subsection{Effect of the error budget}

\begin{table}[!htbp]
\centering
\footnotesize
\setlength{\tabcolsep}{3.6pt}
\caption{Effect of the error budget on signal scale and Sharpe ratio.}\label{tab:4}
\renewcommand{\arraystretch}{1.1}
\begin{adjustbox}{max width=\linewidth}
\begin{tabular}{@{}lcccccc@{}}
\toprule
 &  & \multicolumn{2}{c}{Signal scale ratio} & \multicolumn{2}{c}{Sharpe ratio} &  \\
\cmidrule(lr){3-4} \cmidrule(lr){5-6}
Market & Period & GovE2E & \makecell{Without \\ budget} & GovE2E & \makecell{Without \\ budget} & \makecell{\ensuremath{\Delta}SR [95\% CI] \\ (positive seeds)} \\
\midrule
CSI 300 & In-sample & 0.73 & 2.85 & 0.850 & 0.804 & +0.046 [\ensuremath{-}0.004, +0.097] (12/20) \\
 & Out-of-sample & 0.87 & 3.32 & 0.210 & 0.199 & +0.012 [\ensuremath{-}0.041, +0.065] (10/20) \\
S\&P 500 & In-sample & 0.73 & 3.71 & 0.728 & 0.722 & +0.006 [\ensuremath{-}0.029, +0.039] (11/20) \\
 & Out-of-sample & 0.75 & 3.31 & 1.600 & 1.487 & +0.113 [+0.029, +0.200] (15/20) \\
\bottomrule
\end{tabular}
\end{adjustbox}
\par\vspace{3pt}
\parbox{\linewidth}{\footnotesize Note: \ensuremath{\Delta}SR is GovE2E minus the variant without the error budget; 95\% intervals are obtained from 10,000 bootstrap resamples of the seeds, and the non-inferiority margin is \ensuremath{-}0.08. The calibration of the reported signal after training and its effect on the test error are described in Appendix B.4. 20 seeds.}
\end{table}

The error budget brings the signal scale close to that of realized returns without lowering the mean Sharpe ratio. Without the error budget, the scale of the return signal is 2.85--3.71 times that of realized returns, and every seed has a larger scale than under GovE2E. With the budget, the ratio falls to 0.73--0.87 (Table 4). Compared with the variant without the error budget, GovE2E has a positive mean Sharpe difference in all four market--periods, and the lower bounds of the 95\% intervals all exceed the prespecified non-inferiority margin. On the S\&P 500 out of sample, the mean difference is +0.113 and statistically significant ($p=0.024$).

The error budget also removes the grid search over a fixed weight. In a comparison on the CSI 300 in sample with only the style penalty in weight space (Fig. C.1), the error budget attains a mean Sharpe ratio of 0.874. Across six fixed weights, the fixed-weight error term (Section 4.2) reaches at most 0.866 ($\omega=0.1$; paired $p=0.57$) and 0.77--0.81 at the other five. The error budget uses $\rho=1.25$ directly.

\FloatBarrier
\subsection{Effect of the weight-space governance}

Opening the structural space strengthens style chasing, and the weight-space governance reduces it (Fig. 4, configurations (1), (2), (4) and (5) in Table 3). The two return-head-only training schemes, configurations (1) and (2), yield similar chasing coefficients. From configuration (2) to (4), the chasing coefficient rises by 0.13--0.47 across the four market--periods; from configuration (4) to (5), it falls in all four.

\begin{figure}[!htbp]
\centering
\adjustbox{max width=\linewidth}{\includegraphics{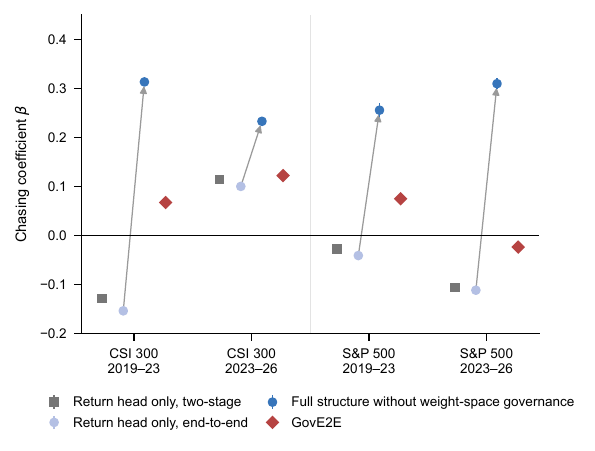}}
\caption{Structural space and style chasing. Chasing coefficients $\beta$ (Section 5.4) of four models in two markets and two periods: the two-stage return-head-only model, the return-head-only end-to-end model, the full structure without weight-space governance, and GovE2E (configurations (1), (2), (4) and (5) in Table 3). Arrows mark the effect of opening the structural space alone, from the return-head-only end-to-end model to the full structure without weight-space governance. 20 seeds; error bars show \ensuremath{\pm}1 standard error and are mostly smaller than the markers.}\label{fig:4}
\end{figure}

In the two main markets, the style exposure added by the structural space loses money in the holding period in two market--periods, the CSI 300 out of sample and the S\&P 500 in sample (Table C.5; the same holds in both CSI 500 periods). In these two market--periods, opening the structural space without weight-space governance does not raise the Sharpe ratio, and on the CSI 300 out of sample the full structure without weight-space governance falls below equal weight. The two losses have different sources. On the S\&P 500 in sample, the loss lies along the historical premium direction, at 22.7 basis points (bp) per window, whereas on the CSI 300 out of sample it comes from exposure orthogonal to that direction, at 38.6 bp per window.

Adding the weight-space governance, from configuration (4) to (5), raises the Sharpe ratio significantly in these two market--periods, by 0.144 and 0.081 (Panel B of Table 3). The CSI 300 does not use the anti-chasing penalty, so its governance consists of the style and active-risk penalties, and the gain there is their combined effect. On the CSI 500, where the added style exposure also loses money in both periods, the governance raises the Sharpe ratio by 0.224 in sample and 0.136 out of sample (Table C.4; 18/20 seeds in both, $p<0.001$). On the CSI 300 in sample and the S\&P 500 out of sample, where the style exposure makes money, the Sharpe ratios with and without the governance do not differ significantly.

\FloatBarrier
\subsection{Sensitivity analysis}

In sample, GovE2E's Sharpe ratio stays above that of equal weight on the CSI 300 for all three holding periods (Table C.6). On the S\&P 500 it is close to that of equal weight at the 20-day holding period and lower at 10 and 15 days. The CSI 300 advantage persists when transaction costs are tripled or execution is delayed by one trading day, and on the S\&P 500 GovE2E stays close to equal weight under these settings. Out of sample with tripled costs, GovE2E's Sharpe ratios are 0.150 on the CSI 300 and 1.542 on the S\&P 500, against 0.087 and 1.485 for equal weight (Table C.6).

\FloatBarrier
\section{Discussion}

\textbf{Opening the structural space and the two constraints.} Letting decision training set both the tilt intensity and the stock-level tilt direction can improve performance, but it can also amplify unfavorable style exposure. Without weight-space governance, opening the structural space raises the Sharpe ratio significantly on the CSI 300 in sample and on the S\&P 500 out of sample, and lowers the mean Sharpe ratio in the other two market--periods, significantly on the S\&P 500 in sample. With governance, GovE2E attains a higher mean Sharpe ratio than the governed return-head-only model in all four, significantly in three (Table 3). The error budget addresses a different problem: adding it does not lower the mean Sharpe ratio, and it brings the signal scale from several times that of realized returns back to a comparable level (Table 4). The two constraints act on different objects and cannot replace each other (Section 4.3). The error budget constrains the signal scale, about which the decision loss carries little information, and the penalties limit the style exposure that the added flexibility allows. Earlier work in decision-focused learning accommodated scale invariance by normalizing predictions \cite{ref10} or stabilized training by regularizing the cost vector \cite{ref15}; here the scale is constrained directly, so the return signal keeps its meaning as a return forecast. The same approach could be applied to other portfolio methods that combine labeled prediction modules with learnable allocation modules, such as distributionally robust end-to-end portfolios that learn the risk tolerance and the degree of robustness \cite{ref9}.

\textbf{Scope of the results.} On the CSI 500 out of sample, GovE2E's Sharpe ratio (0.088) is below that of equal weight (0.439), as are those of the four external baselines and of the return-head-only models (Tables C.1, C.2 and C.4). At a common intensity before capping, the learned tilt directions in this period still outperform the predicted directions of the two-stage model (+0.037, $p=0.017$, Table C.3). Opening the structural space amplifies losses when the added exposures lose money, and weight-space governance reduces this loss but does not remove it.

\textbf{Limitations and future work.} The experiments use a fixed universe of 100 stocks per market, long-only portfolios and execution at the decision-date close (results with execution delayed by one trading day are reported in Table C.6). Propositions 1 and 2 rely on an explicit allocation map that applies cross-sectional standardization followed by softmax. In addition, transaction costs are charged only in the backtest and do not enter the training objective. Which market-conditional penalties are switched on, and coefficients such as $\rho$, $\lambda$ and $\mu$, are fixed once in the in-sample period rather than adjusted to market conditions in the out-of-sample period. Our statistical tests measure stability with respect to training randomness. The out-of-sample period spans about three years, and sampling variation across market paths is not quantified. Future work can proceed in three directions. The first is to extend the analysis of scale invariance and style chasing to mean--variance differentiable optimization layers that take a covariance matrix as input. The second is to let the universe itself adapt to the market and to study the roles of the structural space and the governance as stocks enter and leave it. The third is to incorporate transaction costs into the decision loss and to update the choice of market-conditional penalties and the governance coefficients with new evidence during the out-of-sample period.

\FloatBarrier
\section{Conclusion}

In a fixed investment universe, with cross-sectional standardization, a fixed gain and a fixed temperature, an end-to-end model with only a return head has a nearly constant tilt intensity before capping, and its tilt direction is determined entirely by the return signal. The direction gate and the allocation residual let the model learn the intensity and adjust the tilt direction stock by stock. At a common intensity, the learned directions attain higher mean Sharpe ratios than the predicted directions of a two-stage model in all six market--periods, significantly in five.

Once the structural space is opened, both the scale of the return signal and the style exposure need to be constrained. The error budget brings the signal scale close to that of realized returns and meets the prespecified Sharpe non-inferiority criterion in all four comparisons. Weight-space governance anchored at equal weight reduces active style exposure along historical premia and raises the Sharpe ratio where the added style exposure loses money.

In tests paired over 20 training seeds, GovE2E's out-of-sample Sharpe ratios are significantly higher than those of equal weight and the four external baselines on the CSI 300 and the S\&P 500. On the CSI 500, its out-of-sample Sharpe ratio is below that of equal weight.

\FloatBarrier
\section*{CRediT authorship contribution statement}

\textbf{Huijia Wang:} Conceptualization, Methodology, Software, Formal analysis, Investigation, Data curation, Visualization, Writing -- original draft. \textbf{Angelos Stefanidis:} Supervision, Writing -- review \& editing. \textbf{Zhengyong Jiang:} Supervision, Funding acquisition, Writing -- review \& editing. \textbf{Jionglong Su:} Supervision, Writing -- review \& editing.

\FloatBarrier
\section*{Declaration of competing interest}

The authors declare that they have no known competing financial interests or personal relationships that could have appeared to influence the work reported in this paper.

\FloatBarrier
\section*{Data availability}

The data used in this study are subject to the terms of their providers and cannot be redistributed by the authors. A-share data (historical index constituents, daily prices, daily trading indicators, financial indicators and Shenwan industry classifications) can be obtained from Tushare Pro (\url{https://tushare.pro/}) with a user account. For the S\&P 500, historical constituents were taken from the public sp500nq100 dataset (\url{https://github.com/thuningxu/sp500nq100}), daily prices from Yahoo Finance and, for delisted or acquired firms, from Tiingo, and fundamentals from SEC EDGAR XBRL filings. The code for downloading and processing the data, the run configurations and the window-level results are available at Zenodo (\url{https://doi.org/10.5281/zenodo.24580980}) \cite{refZenodo}.

\FloatBarrier
\section*{Funding}

{\sloppy This work was partially supported by the Xi'an Jiaotong-Liverpool University (XJTLU) Research Development Fund [grant number \mbox{RDF-24-01-020}]. The funder had no role in the study design; in the collection, analysis and interpretation of data; in the writing of the report; or in the decision to submit the article for publication.\par}

\appendix
\section{Proofs}\label{app:proofs}

\textbf{A.1. Proof of Proposition 1.} By Section 3.2, $w^{\mathrm{risk}}_i\propto \exp(z_i/\tau)/\sigma_i\propto V_i\exp(\kappa\bar s_i/\tau)$, and the constant $c_0$ cancels in the normalization. Hence $\ell_i=\kappa\bar s_i/\tau-\log\sum_jV_j\exp(\kappa\bar s_j/\tau)$, where the second term does not depend on $i$, so $\operatorname{sd}(\ell)=(\kappa/\tau)\operatorname{sd}(\bar s)$. Since $\bar s=P\widehat r/\sqrt{v+\varepsilon}$, we have $\mathbf 1^\top\bar s=0$ and $\|\bar s\|^2/n=v/(v+\varepsilon)$, which gives the expression for the intensity. Apart from this factor, the network parameters affect $w^{\mathrm{risk}}$ only through the direction of $\bar s$, that is, only through the tilt direction before capping. $\square$

\textbf{A.2. Proof of Proposition 2.} (1) $P(c\widehat r+c_0\mathbf 1)=cP\widehat r$ and $v(c\widehat r+c_0\mathbf 1)=c^2v(\widehat r)$. Because $c>0$, the standardized signal is unchanged when $\varepsilon=0$, and so are the allocation scores and the weights. For the second part, the compensated score $a'+u(\bar s(\widehat r'),p)=a+u(\bar s(\widehat r),p)$ equals the original score.

(2) Let $\tilde x=P\widehat r$. Since $P^\top=P=P^2$, $\nabla v=(2/n)\tilde x$, and the Jacobian of the standardization is $G=(v+\varepsilon)^{-1/2}P-(v+\varepsilon)^{-3/2}\,\tilde x\tilde x^\top/n$. Hence $G\mathbf 1=0$ and $G\tilde x=\varepsilon(v+\varepsilon)^{-3/2}\tilde x\to0$. $G$ is symmetric. The map (2) may be nondifferentiable at $\bar s_i=0$, and the capping map where the active constraints switch. Wherever the decision pipeline is differentiable, the chain rule gives $\nabla_{\widehat r}L_{\mathrm{dec}}=G\nabla_{\bar s}L_{\mathrm{dec}}$, and $\nabla_{\bar s}L_{\mathrm{dec}}$ is bounded because every map in the pipeline has bounded derivatives; both identities follow. $\square$

\textbf{A.3. Proof of Proposition 3 and the payoff of style chasing.} Equal weight satisfies $\mathbf 1^\top(w_b-e_b)=0$; substituting $r_b=\alpha_b\mathbf 1+Z_bf_b+\epsilon_b$ gives the return decomposition. The residual term $(w_b-e_b)^\top\epsilon_b$ also changes with the weights, so the statement concerns the style component alone: with $\zeta_b=\zeta$ for all $b$, differentiating $-(100/M)\sum_b\zeta^\top f_b$ with respect to $\zeta$ gives $-100$ times the batch mean of $f_b$. Because each batch is a uniformly random subset of the decision dates in the training segment, its expectation is $-100\bar f$. $\square$

Whether chasing pays off depends on premium persistence. For $\lambda>0$, the unconstrained minimizer of the style subproblem $-100\,\zeta^\top\bar f+\lambda\|\zeta\|^2$ is $\zeta^\star=(50/\lambda)\bar f$. If $\bar f\ne0$ and the holding-period factor return is $\varphi$, the resulting style return is $\|\zeta^\star\|\,\xi^\top\varphi$, and its conditional expectation given the training information $\mathcal F$ is $\|\zeta^\star\|\,\pi$, where $\pi=\mathbb E[\xi^\top\varphi\mid\mathcal F]$ is the premium persistence. Indeed, the style subproblem is strictly convex, and its first-order condition $-100\bar f+2\lambda\zeta=0$ gives $\zeta^\star$. For $\bar f\ne0$, substitution into the style return gives $\zeta^{\star\top}\varphi=\|\zeta^\star\|\xi^\top\varphi$. Since $\zeta^\star$ and $\xi$ are determined by the training information $\mathcal F$, $\mathbb E[\zeta^{\star\top}\varphi\mid\mathcal F]=\|\zeta^\star\|\,\mathbb E[\xi^\top\varphi\mid\mathcal F]=\|\zeta^\star\|\pi$. Chasing therefore pays off in expectation only if the premium persists ($\pi>0$) and loses if it reverses ($\pi<0$); the squared penalty reduces the magnitude of $\zeta^\star$ but not its direction. The rule for switching on the anti-chasing penalty uses the sign of the empirical premium persistence for this reason (Appendix C.5).

\textbf{A.4. Scale bound and feasibility of the error budget (Section 4.2).} In the quadratic regime the constraint is equivalent to $\|\widehat r-r\|^2\le\rho\|r\|^2$, and the triangle inequality gives $\|\widehat r\|\le\|r\|+\|\widehat r-r\|\le(1+\sqrt\rho)\|r\|$. For feasibility, fix any direction $y$. Since $\ell_\delta$ is continuous and $B_j>0$, $q_j(\alpha y)\to q_j(0)=1$ as $\alpha\to0^+$; since $\rho>1$, a sufficiently small $\alpha>0$ meets the budget. $\square$

\textbf{A.5. Governance bound and division of labor (Section 4.3).} \emph{Governance bound.} If the trained $\widehat W$ satisfies $J(\widehat W)\le J(e)$, let $\Delta=L_{\mathrm{dec}}(e)-L_{\mathrm{dec}}(\widehat W)$ be the improvement in the decision loss over equal weight. Then
\begin{equation}
\lambda S(\widehat W)+\gamma\bigl(T(\widehat W)-\sqrt{\varepsilon_T}\bigr)+\mu C(\widehat W)\le\Delta ,
\tag{A.1}
\end{equation}
so every unit of active risk must be matched by at least $\gamma$ of decision improvement, and the style exposure $S$ cannot exceed $\Delta/\lambda$. To see this, note that at equal weight $S(e)=C(e)=0$ and $T(e)=\sqrt{\varepsilon_T}$; expanding $J(\widehat W)\le J(e)$ and rearranging gives (A.1). The argument does not require $\widehat W$ to be optimal.

\emph{Division of labor.} $S$, $T$ and $C$ depend only on the weights, so by part 1 of Proposition 2 they are invariant under positive rescaling of the signal when $\varepsilon=0$, and approximately invariant when the cross-sectional signal variance both before and after rescaling is much larger than $\varepsilon>0$, whereas $q_j(\alpha\widehat r)$ varies with $\alpha$ for $\widehat r\ne0$. Conversely, changing the allocation residual with $\widehat r$ fixed can change the weights while leaving $q_j$ unchanged. $\square$

\FloatBarrier
\section{Data and implementation}\label{app:B}
\setcounter{table}{0}\setcounter{figure}{0}

\FloatBarrier
\subsection{Features}

Table B.1 lists the input features used in each market.

\begin{table}[!htbp]
\centering
\footnotesize
\setlength{\tabcolsep}{3.6pt}
\caption{Input features.}\label{tab:B.1}
\renewcommand{\arraystretch}{1.1}
\begin{adjustbox}{max width=\linewidth}
\begin{tabular}{@{}>{\raggedright\arraybackslash}p{.23\linewidth}>{\raggedright\arraybackslash}p{.72\linewidth}@{}}
\toprule
Category & Features \\
\midrule
Price and momentum & 5-day return, 20-day return, momentum strength (S\&P 500: also 12--1-month momentum) \\
Risk and liquidity & 20-day volatility, turnover, 20-day average trading value (log), free-float market capitalization (log) \\
Fundamentals & Earnings yield (TTM), ROE, debt-to-asset ratio (A-shares: also year-on-year net income growth) \\
\bottomrule
\end{tabular}
\end{adjustbox}
\par\vspace{3pt}
\parbox{\linewidth}{\footnotesize Note: Each market uses 11 features; for the S\&P 500, 12--1-month momentum replaces year-on-year net income growth. Momentum strength is the 20-day stochastic oscillator $(P-L^{20})/(H^{20}-L^{20})$, where $P$ is the close and $H^{20}$ and $L^{20}$ are the highest high and lowest low over the past 20 trading days; it lies between 0 and 1. TTM, trailing twelve months; ROE, return on equity.}
\end{table}

On each trading day, features are processed with that day's historical constituents as the reference: they are first clipped at the median plus or minus five times the median absolute deviation (MAD) and then standardized with the constituents' cross-sectional mean and standard deviation. For A-shares, industries follow the historical Shenwan level-1 classification, and dates before a stock's first record in the industry data source take its first recorded classification. Fundamental features are standardized within these industries, falling back to the parameters of all constituents when an industry has too few constituents. Fundamentals are aligned to their availability dates: for A-shares, the announcement date of the financial report, matched forward to the first trading day after the announcement; for the S\&P 500, the date on which the report was filed with the SEC. Each decision date therefore uses only financial information that was public at the time.

\FloatBarrier
\subsection{Implementation of the external baselines}

The four external baselines share the stock pool, window, cost rates, random seeds, epoch limit and early-stopping rule with GovE2E. They are connected to the same allocation layer without the direction gate and the allocation residual, and use the standardized return signal directly as the score ($\kappa=1$ in Proposition 1). Their training procedures follow the original papers:

\begin{itemize}
\item \textbf{PTO} trains the return signal on the prediction loss only;
\item \textbf{DFF} pretrains on the prediction loss and then fine-tunes on the decision loss with a bounded multiplicative correction, with the correction factor restricted to 0.75--1.25;
\item \textbf{PGL-DFL} uses the setting of the original paper in which the weight on the prediction gradient decays gradually;
\item \textbf{LCGLN} follows the model-based sampling of the original public code. In each window, 8 candidate predictions are generated to train the surrogate loss network: one is the realized returns, and the other seven are the predictions of a same-architecture model trained on the prediction loss alone after epochs 2 to 8. Each candidate covers all decision dates and stocks in the training segment. The surrogate network is trained for at most 100 epochs with a patience of 10.
\end{itemize}

\FloatBarrier
\subsection{Computation of the mechanism metrics}

All metrics except the persistence of active returns are computed per seed and then averaged across seeds.

\begin{itemize}
\item \textbf{Style factors and factor returns.} The $K=11$ input features are standardized within the valid stocks of each day. On each trading day, 20-day forward returns are regressed on a constant and the style factors by equal-weighted cross-sectional least squares without industry dummies, and the coefficients are $f$.
\item \textbf{Historical premium and the signs used by the anti-chasing penalty.} Two premium estimates are used. For the mechanism metrics, the premium is the mean factor return over the 392 trading days that precede the decision date by more than 20 days, so that all their labels are realized, and $\xi_t^{\mathrm{hist}}$ is its direction. For the anti-chasing penalty, the premium is the mean factor return over the 252 days of the training segment of the current window, and $\chi_k$ is the sign of its $k$th component.
\item \textbf{Chasing coefficient, style return and premium persistence.} The active style exposure $\zeta_t=Z_t^\top(w_t-e_t)$ is computed from factor values on the first day of the test period. The chasing coefficient $\beta$ is the mean of $(\xi_t^{\mathrm{hist}})^\top \zeta_t$ over all decision dates. The style return is the inner product of $\zeta_t$ and the realized holding-period factor return $\varphi_t$ (bp per window), and the stock-selection return is the active return minus the style return. The style return is further split into the component along the historical premium direction, $\bigl((\xi_t^{\mathrm{hist}})^\top\zeta_t\bigr)\bigl((\xi_t^{\mathrm{hist}})^\top\varphi_t\bigr)$, and the remaining orthogonal component. The rule for switching on the anti-chasing penalty (Appendix C.5) uses the empirical premium persistence $\widehat{\pi}$, the mean of $(\xi_t^{\mathrm{hist}})^\top\varphi_t$ over decision dates.
\item \textbf{Persistence of active returns.} The active return is that of the model with only the style penalty (the common core), measured relative to equal weight. For each seed and window, we pair the average active return over the previous six windows with the active return in the next window. The pairs of all seeds are pooled, and the persistence is their correlation, computed once.
\item \textbf{Tilt intensity.} The cross-sectional standard deviation of the log tilt $\ell_i$ (Section 4.1), computed window by window.
\end{itemize}

\FloatBarrier
\subsection{Calibration of the reported return signal}

After training in each window, the return signal is rescaled for reporting. The rescaling factor is the largest value not exceeding one under which the validation error stays within the stricter of two thresholds, $\rho$ times the training benchmark $B_j$ and $\rho$ times the error of predicting zero on the validation segment (only the latter when the former cannot be met). The allocation uses the signal before rescaling, so the weights and all economic results are unchanged. In the out-of-sample period, the signal is rescaled in 67.2\% of windows on the CSI 300 and 81.5\% on the S\&P 500, and among the rescaled windows the median factors are 0.62 and 0.78. The rescaling lowers the out-of-sample test MAE of the reported signal for all 20 seeds, by 8.5\% on the CSI 300 and 5.8\% on the S\&P 500. The signal scale ratios in Section 6.3 are computed from the signal before rescaling.

\FloatBarrier
\subsection{Satisfaction of the error budget}

The error budget is imposed approximately with a minibatch augmented Lagrangian (Section 4.4). For the models selected in the out-of-sample period, the error ratio on the training segment is within $\rho=1.25$ in 88.4\% of seed--windows on the CSI 300 (672 of 760), 88.3\% on the CSI 500 (671 of 760) and 79.9\% on the S\&P 500 (575 of 720). The median ratios are 1.155, 1.147 and 1.148, respectively. When the epoch is selected (step 2 of Algorithm 1), it is common that no epoch meets the budget on the validation segment. In the out-of-sample period, this happens in 45.4\% of the training runs for the candidate values of $\gamma$ on the CSI 300 (1035 of 2280) and in 44.3\% on the S\&P 500 (319 of 720). The epoch whose validation error ratio exceeds $\rho$ by the least is then taken. The augmented Lagrangian constrains the error ratio only on the training segment, so the ratio on the validation segment can be higher. The scale bound of Section 4.2 applies to predictions that meet the budget.

\FloatBarrier
\subsection{Capping}

The capping map $\mathfrak R_t$ in Eq.~(1) alternates the following three steps until the largest violation of the single-stock cap, the industry cap and the budget constraint is at most $10^{-6}$ (at most 50 iterations):

\begin{enumerate}
\item Single-stock capping: weights above $c_s=0.08$ are cut to $c_s$, and the total excess is distributed to the other stocks in proportion to their remaining room $[c_s-w_i]_+$.
\item Industry capping: in each industry whose total weight $W_k$ exceeds $c_g=0.30$, the weights are scaled by $c_g/W_k$; the total excess is distributed to the other industries in proportion to their remaining room and split equally among the stocks within each industry.
\item Single-stock capping is applied once more.
\end{enumerate}

Each step consists of capping, proportional scaling and redistribution in proportion to remaining room, so the map is smooth away from the points where the active constraints switch, and its gradient is obtained by automatic differentiation.

\FloatBarrier

\FloatBarrier
\section{Additional results}\label{app:C}
\setcounter{table}{0}\setcounter{figure}{0}

\subsection{Overall performance}

Table C.1 summarizes the tests against equal weight in all nine market--periods. Besides the CSI 300 and S\&P 500 in the two periods of Table 2, it covers the CSI 500 and an early test period (2015--2018). The CSI 500 is evaluated under the same protocol; by the rule of Section 4.4, its governance consists of the style penalty and window-by-window selection of the active-risk penalty. The early test period uses a different stock pool, with 49 holding periods for the A-share markets and 51 for the S\&P 500. Table C.2 reports paired tests of GovE2E against each external baseline in the out-of-sample period.

\begin{table}[!htbp]
\centering
\footnotesize
\setlength{\tabcolsep}{3.6pt}
\caption{Sharpe difference between GovE2E and equal weight in nine market--periods.}\label{tab:C.1}
\renewcommand{\arraystretch}{1.1}
\begin{adjustbox}{max width=\linewidth}
\begin{tabular}{@{}llccc@{}}
\toprule
Market & Period & SR (mean $\pm$ s.d.) & Equal-weight SR & $\Delta$SR [95\% CI] (positive seeds) \\
\midrule
CSI 300 & Early test & 0.208 $\pm$ 0.059 & 0.099 & +0.109 [+0.086, +0.135]$^{**}$ (20/20) \\
 & In-sample & 0.850 $\pm$ 0.103 & 0.698 & +0.152 [+0.108, +0.196]$^{**}$ (19/20) \\
 & Out-of-sample & 0.210 $\pm$ 0.105 & 0.092 & +0.118 [+0.073, +0.162]$^{**}$ (17/20) \\
CSI 500 & Early test & 0.198 $\pm$ 0.047 & 0.051 & +0.147 [+0.127, +0.167]$^{**}$ (20/20) \\
 & In-sample & 0.813 $\pm$ 0.120 & 0.720 & +0.093 [+0.045, +0.146]$^{**}$ (16/20) \\
 & Out-of-sample & 0.088 $\pm$ 0.118 & 0.439 & \ensuremath{-}0.351 [\ensuremath{-}0.400, \ensuremath{-}0.298]$^{**}$ (0/20) \\
S\&P 500 & Early test & 0.634 $\pm$ 0.116 & 0.652 & \ensuremath{-}0.018 [\ensuremath{-}0.066, +0.033] (8/20) \\
 & In-sample & 0.728 $\pm$ 0.087 & 0.709 & +0.019 [\ensuremath{-}0.017, +0.055] (10/20) \\
 & Out-of-sample & 1.600 $\pm$ 0.182 & 1.490 & +0.110 [+0.034, +0.190]$^{*}$ (13/20) \\
\bottomrule
\end{tabular}
\end{adjustbox}
\par\vspace{3pt}
\parbox{\linewidth}{\footnotesize Note: 20 seeds; SR is reported as the mean $\pm$ the standard deviation across seeds. $\Delta$SR is GovE2E minus equal weight, with the 95\% interval from 10,000 bootstrap resamples of the seeds and the number of seeds with a positive difference; * and ** denote Wilcoxon $p$ $<$ 0.05 and $p$ $<$ 0.01.}
\end{table}

GovE2E's Sharpe ratio is significantly higher than that of equal weight in six of the nine market--periods. The differences on the S\&P 500 in the early test and in-sample periods are not significant, and the CSI 500 out-of-sample difference is significantly negative.

\begin{table}[!htbp]
\centering
\footnotesize
\setlength{\tabcolsep}{3.6pt}
\caption{Paired tests of GovE2E against the external baselines in the out-of-sample period.}\label{tab:C.2}
\renewcommand{\arraystretch}{1.1}
\begin{adjustbox}{max width=\linewidth}
\begin{tabular}{@{}llccc@{}}
\toprule
Market & Baseline & Baseline SR & $\Delta$SR (positive seeds) & $p$ \\
\midrule
CSI 300 & PTO & 0.075 & +0.136 (17/20) & $<$0.001 \\
 & DFF & 0.057 & +0.154 (17/20) & $<$0.001 \\
 & PGL-DFL & 0.103 & +0.108 (16/20) & 0.002 \\
 & LCGLN & 0.137 & +0.073 (16/20) & 0.014 \\
S\&P 500 & PTO & 1.443 & +0.157 (16/20) & 0.001 \\
 & DFF & 1.450 & +0.150 (15/20) & 0.002 \\
 & PGL-DFL & 1.440 & +0.160 (17/20) & $<$0.001 \\
 & LCGLN & 1.403 & +0.197 (18/20) & $<$0.001 \\
\bottomrule
\end{tabular}
\end{adjustbox}
\par\vspace{3pt}
\parbox{\linewidth}{\footnotesize Note: $\Delta$SR is GovE2E minus the baseline, paired over 20 seeds; $p$ is from the Wilcoxon signed-rank test. On the CSI 500, the out-of-sample Sharpe ratios of PTO, DFF, PGL-DFL and LCGLN are 0.316, 0.309, 0.313 and 0.417, against 0.088 for GovE2E and 0.439 for equal weight.}
\end{table}

\FloatBarrier
\subsection{Structural space}

This section reports whether, at a common intensity before capping, the learned tilt direction outperforms the predicted direction of the two-stage model (Table C.3); whether tilt intensity alone can substitute for the structural space (Table C.4); and whether the active return gained by opening the structural space comes from style exposure or from stock selection (Table C.5).

Table C.3 compares tilt directions. GovE2E's direction is the log tilt of its final weights, after weight-space governance and capping; the direction of the two-stage model (configuration (1) in Table 3) is its return forecast. Both are standardized cross-sectionally, denoted $\tilde\ell$. With a return head only, the log tilt before capping is a positive multiple of the standardized forecast plus a constant (Proposition 1), so the two choices coincide before capping. The weights are then rebuilt at a common intensity $h=0.5$ before capping as $w\propto\exp(h\tilde\ell)/\sigma$; after the same capping and cost accounting, the two portfolios differ only in their tilt direction. Since $\log(e_i/V_i)$ equals $\log\sigma_i$ plus a constant, moving the weights from the inverse-volatility portfolio toward equal weight is itself a tilt along $\log\sigma$. The orthogonalized column therefore removes the component parallel to $\log\sigma$ from GovE2E's direction and standardizes it again, leaving the two-stage direction unchanged. With $g$ the cross-sectionally standardized $\log\sigma$ and $n$ the number of valid stocks,
\begin{equation}
\tilde\ell^{\perp}=\mathrm{std}\Bigl(\tilde\ell-\frac{\tilde\ell^\top g}{n}\,g\Bigr),
\tag{C.1}
\end{equation}
where $\mathrm{std}(\cdot)$ denotes cross-sectional standardization, and $\tilde\ell^{\perp}$ replaces $\tilde\ell$ in the rebuilt weights.

\begin{table}[!htbp]
\centering
\footnotesize
\setlength{\tabcolsep}{3.6pt}
\caption{Sharpe difference between learned and predicted directions at a common intensity before capping.}\label{tab:C.3}
\renewcommand{\arraystretch}{1.1}
\begin{adjustbox}{max width=\linewidth}
\begin{tabular}{@{}lcc@{}}
\toprule
Market--period & Original & Orthogonalized \\
\midrule
CSI 300 in-sample & +0.051 (17/20, $<0.001$) & +0.028 (16/20, 0.017) \\
CSI 300 out-of-sample & +0.108 (19/20, $<0.001$) & +0.122 (19/20, $<0.001$) \\
CSI 500 in-sample & +0.109 (19/20, $<0.001$) & +0.098 (19/20, $<0.001$) \\
CSI 500 out-of-sample & +0.037 (14/20, 0.017) & +0.041 (17/20, 0.004) \\
S\&P 500 in-sample & +0.059 (17/20, $<0.001$) & +0.078 (19/20, $<0.001$) \\
S\&P 500 out-of-sample & +0.042 (12/20, 0.14) & +0.017 (11/20, 0.60) \\
\bottomrule
\end{tabular}
\end{adjustbox}
\par\vspace{3pt}
\parbox{\linewidth}{\footnotesize Note: Paired Sharpe difference between the direction learned by GovE2E and the direction predicted by the two-stage model (configuration (1) in Table 3). Numbers in parentheses are the seeds with a positive difference and the $p$-value of the Wilcoxon signed-rank test. 20 seeds.}
\end{table}

At a common intensity before capping, portfolios rebuilt from GovE2E's learned directions attain higher mean Sharpe ratios than those rebuilt from the predicted directions of the two-stage model in all six market--periods. The difference is significant in five, with the S\&P 500 out-of-sample comparison as the exception. The mean difference stays positive in all six market--periods after orthogonalization, so the learned direction is not merely a tilt toward low or high volatility.

\begin{table}[!htbp]
\centering
\footnotesize
\setlength{\tabcolsep}{3.6pt}
\caption{Can tilt intensity substitute for the structural space? (Sharpe ratio)}\label{tab:C.4}
\renewcommand{\arraystretch}{1.1}
\begin{adjustbox}{max width=\linewidth}
\begin{tabular}{@{}>{\raggedright\arraybackslash}p{.27\linewidth}ccccccc@{}}
\toprule
 & \multicolumn{2}{c}{CSI 300} & \multicolumn{2}{c}{CSI 500} & \multicolumn{2}{c}{S\&P 500} &  \\
\cmidrule(lr){2-3} \cmidrule(lr){4-5} \cmidrule(lr){6-7}
Configuration & In & Out & In & Out & In & Out & \makecell{Tilt intensity \\ (out)} \\
\midrule
GovE2E & 0.850 & 0.210 & 0.813 & 0.088 & 0.728 & 1.600 & 1.02--1.30 \\
Full structure without weight-space governance & 0.854 & 0.066 & 0.589 & \ensuremath{-}0.048 & 0.647 & 1.641 & 1.43--1.55 \\
End-to-end, return head only & 0.647 & 0.121 & 0.684 & 0.367 & 0.711 & 1.409 & 0.166 \\
End-to-end, return head only, learnable global gain & 0.689 & -- & 0.705 & -- & 0.720 & -- & -- \\
Two-stage, return head only & 0.639 & 0.095 & 0.696 & 0.363 & 0.705 & 1.392 & 0.167 \\
Two-stage, intensity tuned ex post & 0.727 & 0.095 & 0.696 & 0.363 & 0.705 & 1.483 & -- \\
Same-pool rebalanced equal weight & 0.698 & 0.092 & 0.720 & 0.439 & 0.709 & 1.490 & -- \\
\bottomrule
\end{tabular}
\end{adjustbox}
\par\vspace{3pt}
\parbox{\linewidth}{\footnotesize Note: In, in-sample; Out, out-of-sample. ``End-to-end, return head only'' and ``Two-stage, return head only'' are configurations (2) and (1) in Table 3; neither has weight-space governance. Tilt intensity is the cross-sectional standard deviation of the log tilt in the out-of-sample period, with the range across the three stock pools; for the four external baselines it is about 0.33. ``Intensity tuned ex post'' replays the stored predictions at 8 intensity levels: the Sharpe ratio is first averaged over the 20 seeds at each level, the level with the highest mean is taken, and the paired tests use that level; it exceeds the original intensity of 1/6 only on the CSI 300 in sample (1.25) and on the S\&P 500 out of sample (0.5). The learnable global gain was run only in the in-sample period, so its out-of-sample entries are marked --. The tilt intensity is marked -- for the ex post tuning, whose intensity is set before capping, and does not apply to equal weight. 20 seeds.}
\end{table}

Intensity alone cannot substitute for the structural space. In three of the four market--periods of the two main markets, the variant with intensity tuned ex post still falls clearly behind a model with the structural space. On the CSI 300 it is 0.127 below the full structure without weight-space governance in sample (15/20, $p=0.002$) and 0.116 below GovE2E out of sample (17/20, $p<0.001$). On the S\&P 500 it is 0.158 below the full structure without weight-space governance out of sample (15/20, $p=0.001$). On the S\&P 500 in sample it is 0.023 below GovE2E (12/20, $p=0.29$). Adding a global gain learned by the decision loss to the return-head-only model raises the intensity in the last window to four to five times its original value, yet in none of the three stock pools does it exceed GovE2E in sample.

Table C.5 decomposes active returns into style returns and stock-selection returns. The active return in holding period $t$ is
\begin{equation}
(w_t-e_t)^\top r_t=\zeta_t^\top\varphi_t+\bigl[(w_t-e_t)^\top r_t-\zeta_t^\top\varphi_t\bigr],
\tag{C.2}
\end{equation}
where the first term is the style return and the second, the residual after removing the contribution of the 11 style factors, is the stock-selection return (Appendix B.3); the style return is further split into components along and orthogonal to the historical premium direction (Appendix B.3). ``Opening the structural space'' compares the full structure without weight-space governance with the return-head-only model without it (configurations (4) and (2) in Table 3); the last column compares GovE2E with the governed return-head-only model (configurations (5) and (3)).

\begin{table}[!htbp]
\centering
\footnotesize
\setlength{\tabcolsep}{3.6pt}
\caption{Style and stock-selection components of active returns (bp per window).}\label{tab:C.5}
\renewcommand{\arraystretch}{1.1}
\begin{adjustbox}{max width=\linewidth}
\begin{tabular}{@{}lccccc@{}}
\toprule
 & \multicolumn{4}{c}{Opening the structural space} & \makecell{GovE2E vs. \\ return head only} \\
\cmidrule(lr){2-5}
Market--period & \makecell{Style \\ return} & \makecell{Along \\ premium} & Orthogonal & \makecell{Stock \\ selection} & \makecell{Stock \\ selection} \\
\midrule
CSI 300 in-sample & +36.3 & \ensuremath{-}19.6 & +56.0 & +9.6 (16/20) & +13.2 (15/20) \\
CSI 300 out-of-sample & \ensuremath{-}20.0 & +18.6 & \ensuremath{-}38.6 & +14.7 (16/20) & +17.9 (18/20) \\
CSI 500 in-sample & \ensuremath{-}34.4 & \ensuremath{-}17.9 & \ensuremath{-}16.5 & +31.8 (19/20) & +26.1 (19/20) \\
CSI 500 out-of-sample & \ensuremath{-}39.6 & \ensuremath{-}0.9 & \ensuremath{-}38.7 & \ensuremath{-}22.8 (1/20) & \ensuremath{-}16.2 (3/20) \\
S\&P 500 in-sample & \ensuremath{-}11.0 & \ensuremath{-}22.7 & +11.7 & +13.4 (20/20) & +1.1 (11/20) \\
S\&P 500 out-of-sample & +32.4 & +31.3 & +1.2 & +26.6 (19/20) & +12.4 (16/20) \\
\bottomrule
\end{tabular}
\end{adjustbox}
\par\vspace{3pt}
\parbox{\linewidth}{\footnotesize Note: Each column is the seed mean of the difference between the two configurations; numbers in parentheses are the seeds with a positive difference. 20 seeds.}
\end{table}

The stock-selection return from opening the structural space is positive in five market--periods; the only negative case, the CSI 500 out of sample, also has a negative style return (see Section 7). The sign of the style return varies across markets and periods, and this is the component that the weight-space governance targets (Section 6.4). The component along the historical premium direction is negative in the in-sample period of all three stock pools and positive on the CSI 300 and S\&P 500 out of sample. The style losses on the CSI 300 and CSI 500 out of sample come mainly from the orthogonal component.

\FloatBarrier
\subsection{Error budget versus a fixed-weight error term}

Fig. C.1 compares the error budget with the fixed-weight error term (Section 4.2), using only the style penalty in weight space ($\lambda=1$). As the fixed weight $\omega$ increases, the mean signal scale ratio falls at each step and the mean Sharpe ratio fluctuates. Relative to the configuration without an error term, the error budget lowers the mean signal scale ratio from 2.71 to 0.75 and significantly raises the Sharpe ratio (paired difference +0.082, Wilcoxon $p=0.002$). Its Sharpe ratio does not differ significantly from that of the best fixed weight, $\omega=0.1$ ($p=0.57$), and it uses $\rho=1.25$ directly, avoiding a grid search over $\omega$.

\begin{figure}[!htbp]
\centering
\adjustbox{max width=\linewidth}{\includegraphics{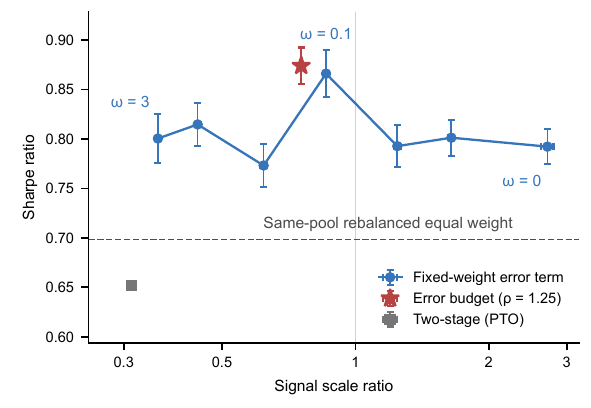}}
\caption{Fixed-weight error term versus error budget in the CSI 300 in-sample period. The fixed-weight and error-budget configurations use only the style penalty in weight space ($\lambda=1$). From left to right, the blue line connects fixed weights $\omega=3,\,1,\,0.3,\,0.1,\,0.03,\,0.01,\,0$, with $\omega=0$ denoting no error term. The red star marks the error budget ($\rho=1.25$), the gray square marks PTO, and the dashed horizontal line marks same-pool rebalanced equal weight. The signal scale ratio is the cross-sectional standard deviation of the return signal divided by that of realized returns, averaged over rolling windows. Model points are means over the same 20 random seeds. Error bars show one standard error in each direction.}\label{fig:3}
\end{figure}

\FloatBarrier
\subsection{Sensitivity analysis}

Table C.6 examines whether GovE2E's advantage over equal weight is robust to the holding period (Panel A, in-sample period) and to transaction costs and execution timing (Panels B and C). It reports Sharpe ratios only.

\begin{table}[!htbp]
\centering
\footnotesize
\setlength{\tabcolsep}{3.6pt}
\caption{Sensitivity to the holding period, transaction costs and execution timing (Sharpe ratio).}\label{tab:C.6}
\renewcommand{\arraystretch}{1.1}
\begin{adjustbox}{max width=\linewidth}
\begin{tabular}{@{}lcccccc@{}}
\toprule
 & \multicolumn{2}{c}{CSI 300} & \multicolumn{2}{c}{CSI 500} & \multicolumn{2}{c}{S\&P 500} \\
\cmidrule(lr){2-3} \cmidrule(lr){4-5} \cmidrule(lr){6-7}
Setting & GovE2E & Equal weight & GovE2E & Equal weight & GovE2E & Equal weight \\
\midrule
\multicolumn{7}{@{}l}{\emph{Panel A: Holding period (in-sample period)}} \\
10 days & \textbf{0.857} & 0.696 & \textbf{0.836} & 0.718 & 0.696 & \textbf{0.768} \\
15 days & \textbf{0.832} & 0.747 & \textbf{1.006} & 0.814 & 0.658 & \textbf{0.730} \\
20 days (main setting) & \textbf{0.850} & 0.698 & \textbf{0.813} & 0.720 & \textbf{0.728} & 0.709 \\
\multicolumn{7}{@{}l}{\emph{Panel B: Costs and execution timing (in-sample period)}} \\
Costs $\times$2 & \textbf{0.822} & 0.696 & \textbf{0.788} & 0.717 & \textbf{0.715} & 0.708 \\
Costs $\times$3 & \textbf{0.794} & 0.693 & \textbf{0.763} & 0.715 & 0.702 & \textbf{0.707} \\
One-day delay & \textbf{0.856} & 0.728 & \textbf{0.815} & 0.714 & \textbf{0.807} & 0.803 \\
\multicolumn{7}{@{}l}{\emph{Panel C: Costs and execution timing (out-of-sample period)}} \\
Base costs & \textbf{0.210} & 0.092 & 0.088 & \textbf{0.439} & \textbf{1.600} & 1.490 \\
Costs $\times$2 & \textbf{0.180} & 0.090 & 0.061 & \textbf{0.436} & \textbf{1.571} & 1.488 \\
Costs $\times$3 & \textbf{0.150} & 0.087 & 0.034 & \textbf{0.433} & \textbf{1.542} & 1.485 \\
One-day delay & \textbf{0.209} & 0.116 & 0.141 & \textbf{0.427} & \textbf{1.324} & 1.295 \\
\bottomrule
\end{tabular}
\end{adjustbox}
\par\vspace{3pt}
\parbox{\linewidth}{\footnotesize Note: Panel A retrains the model with labels of the corresponding horizon $H$; the volatility window of the allocation layer and the lengths of the purge and the label-realization segment are also set to $H$ (Sections 3.2 and 5.2). In Panels B and C, the holding period is 20 days; costs $\times$2 and $\times$3 scale all transaction costs with the weights unchanged, and the one-day delay executes the same target weights one trading day later and holds them for 20 days, with equal weight treated in the same way. Bold marks the higher value within each market. 20 seeds.}
\end{table}

In sample, GovE2E's Sharpe ratio on the CSI 300 and the CSI 500 exceeds that of equal weight under all three holding periods, both cost multipliers and the one-day delay. On the S\&P 500, the two are close at the 20-day holding period, under both cost multipliers and with the one-day delay, and GovE2E is lower at 10 and 15 days. Out of sample, with costs tripled GovE2E still exceeds equal weight on the CSI 300 and the S\&P 500 (0.150 against 0.087, and 1.542 against 1.485). The one-day delay lowers both Sharpe ratios on the S\&P 500, with GovE2E remaining slightly ahead.

\FloatBarrier
\subsection{Market-conditional penalties}

The style penalty is switched on in all markets. Each of the other two penalties relies on an assumption about the market, and the two assumptions are checked in a fixed order on in-sample data, using only the signs of the indicators defined in Appendix B.3:
\begin{enumerate}
\item \emph{Active-risk penalty.} Its coefficient $\gamma$ is selected in each window on the validation segment, which presumes that a value selected there remains suitable for the next holding period. The penalty is switched on when the persistence of active returns across windows is positive.
\item \emph{Anti-chasing penalty.} It shrinks exposure aligned with the training-period premium, which presumes that the return to such exposure does not persist; by Appendix A.3, chasing pays off in expectation only if the premium persists. The penalty is switched on when both active-return persistence and the empirical premium persistence $\widehat{\pi}$ are negative. When active-return persistence is positive, the returns to the portfolio's deviations tend to carry over between windows, and the penalty stays off.
\end{enumerate}

Table C.7 reports the indicator behind each check together with the effect of the corresponding penalty on the Sharpe ratio. The effect is measured as a paired difference relative to the common core, that is, the full structure with the error budget and the style penalty but without the market-conditional penalties. Which penalties are switched on is decided in advance from the signs in the in-sample period; the table also reports the early test period (2015--2018).

\begin{table}[!htbp]
\centering
\footnotesize
\setlength{\tabcolsep}{3.2pt}
\caption{Evidence for switching on the market-conditional penalties.}\label{tab:C.7}
\renewcommand{\arraystretch}{1.1}
\begin{adjustbox}{max width=\linewidth}
\begin{tabular}{@{}llccccc@{}}
\toprule
 & & \multicolumn{2}{c}{Active-risk penalty} & \multicolumn{3}{c}{Anti-chasing penalty} \\
\cmidrule(lr){3-4} \cmidrule(lr){5-7}
Market & Period & \makecell{Active-return \\ persistence} & \makecell{Effect of \\ selecting $\gamma$} & \makecell{Empirical premium \\ persistence $\widehat{\pi}$ (bp)} & \makecell{Style return \\ (bp/window)} & \makecell{Effect of the \\ penalty} \\
\midrule
CSI 300 & 2019--2023 & +0.03 & \makecell[tc]{\ensuremath{-}0.024 \\ (8/20, \emph{p} = 0.31)} & \ensuremath{-}32 & +6.7 & \makecell[tc]{\ensuremath{-}0.124 \\ (2/20, \emph{p} $<$ 0.001)} \\
 & 2015--2018 & \ensuremath{-}0.21 & \makecell[tc]{\ensuremath{-}0.030 \\ (4/20, \emph{p} = 0.11)} & +71 & +38.6 & \makecell[tc]{\ensuremath{-}0.041 \\ (4/20, \emph{p} = 0.004)} \\
CSI 500 & 2019--2023 & +0.07 & \makecell[tc]{+0.115 \\ (16/20, \emph{p} = 0.001)} & \ensuremath{-}11 & \ensuremath{-}13.6 & \makecell[tc]{\ensuremath{-}0.036 \\ (9/20, \emph{p} = 0.20)} \\
 & 2015--2018 & +0.21 & \makecell[tc]{\ensuremath{-}0.033 \\ (7/20, \emph{p} = 0.012)} & +101 & +81.1 & \makecell[tc]{\ensuremath{-}0.080 \\ (3/20, \emph{p} $<$ 0.001)} \\
S\&P 500 & 2019--2023 & \ensuremath{-}0.06 & \makecell[tc]{\ensuremath{-}0.043 \\ (6/20, \emph{p} = 0.048)} & \ensuremath{-}41 & \ensuremath{-}9.1 & \makecell[tc]{+0.024 \\ (14/20, \emph{p} = 0.16)} \\
 & 2015--2018 & \ensuremath{-}0.03 & \makecell[tc]{+0.012 \\ (11/20, \emph{p} = 0.70)} & \ensuremath{-}10 & \ensuremath{-}4.9 & \makecell[tc]{+0.077 \\ (15/20, \emph{p} = 0.012)} \\
\bottomrule
\end{tabular}
\end{adjustbox}
\par\vspace{3pt}
\parbox{\linewidth}{\footnotesize Note: Active-return persistence is the correlation between the average active return of the common core relative to equal weight over the previous six windows and its active return in the next window, computed once from the pairs of all seeds pooled; $\widehat{\pi}$ and the style return are defined in Appendix B.3, and style returns are those of the common core. Both effects are paired Sharpe differences relative to the common core, with the number of positive seeds and the $p$-value of the Wilcoxon signed-rank test in parentheses. 20 seeds.}
\end{table}

In the in-sample period (2019--2023), window-by-window selection of $\gamma$ helps on the CSI 500, where active returns are positively persistent, and hurts on the S\&P 500, where they are negatively persistent. On the CSI 300, where persistence is weakly positive, it is neutral. This pattern is in line with the condition for switching on the active-risk penalty. In the early test period (2015--2018), the pattern does not hold: on the CSI 500, where persistence is +0.21, selecting $\gamma$ lowers the Sharpe ratio (\ensuremath{-}0.033, $p=0.012$), and its effects on the CSI 300 and the S\&P 500 are not significant. Out of sample, it is the main source of gains on the CSI 300 (+0.106, $p=0.006$).

The style return of the common core has the same sign as $\widehat{\pi}$ in five of six market--periods, and $\widehat{\pi}$ changes sign over time: premia persisted in both A-share stock pools in 2015--2018 and reversed in all three stock pools in 2019--2023. Predicting next-period premia from realized factor returns yields predictive $R^2$ values between \ensuremath{-}0.08 and +0.04 for all five estimators: the training-period mean, that mean scaled by an estimated persistence shrunk toward zero or toward one, the long-run mean, and the long-run mean plus the shrunk deviation of the training-period mean from it. The anti-chasing penalty shrinks only exposure aligned with the training-period premium. On the S\&P 500 it turns the style return from negative to positive (in sample, \ensuremath{-}9.1 to +6.1 bp per window), whereas raising the undirected style penalty to $\lambda=2$ or 3 yields Sharpe ratios of only 0.704 and 0.699, against 0.728 with the anti-chasing penalty. In the A-share stock pools, the anti-chasing penalty lowers the mean Sharpe ratio in all four market--periods, significantly in three. On the CSI 300 in 2019--2023, where the profitable exposure is concentrated in factors with the same sign as the training-period premium, it turns the style return of the common core from +6.7 to \ensuremath{-}5.5 bp per window. The effect of the anti-chasing penalty is therefore positive only on the S\&P 500, where active-return persistence and $\widehat{\pi}$ are both negative, and it is significant there in 2015--2018. In the A-share stock pools in 2019--2023, active-return persistence is positive and the anti-chasing penalty does not help although $\widehat{\pi}$ is also negative, which is consistent with checking active-return persistence first.

\FloatBarrier
\section*{Declaration of generative AI and AI-assisted technologies in the manuscript preparation process}

During the preparation of this work, the authors used Claude (Anthropic) to assist with writing and checking parts of the code and with language editing. After using this tool, the authors reviewed and edited the content as needed and take full responsibility for the content of the published article.

\end{document}